\documentclass[fleqn,usenatbib]{mnras}

\usepackage{newtxtext,newtxmath}

\usepackage[T1]{fontenc}

\DeclareRobustCommand{\VAN}[3]{#2}
\let\VANthebibliography\thebibliography
\def\thebibliography{\DeclareRobustCommand{\VAN}[3]{##3}\VANthebibliography}

\usepackage{soul,xcolor}
\usepackage{fix-cm}
\usepackage{rotating}
\usepackage{caption}
\usepackage{subcaption}
\usepackage{booktabs}
\usepackage{multirow}
\usepackage[normalem]{ulem} 

\usepackage{graphicx}	
\usepackage{amsmath}	

\title[Recovering groups around clusters]{Identifying groups and recovering their member galaxies in cluster infall regions}

\author[R. Jordan et al.]{Rhys Jordan\(^{1}\)\thanks{E-mail: rhys.jordan@nottingham.ac.uk},
Meghan E. Gray\(^{1}\),
Alfonso Arag\'{o}n-Salamanca\(^{1}\),
Steven P. Bamford\(^{1}\),
Frazer R. Pearce\(^{1}\),
\newauthor
and Roan Haggar\(^{2}\)
\\
\(^{1}\)School of Physics and Astronomy, University of Nottingham, Nottingham NG7 2RD, UK\\
\(^{2}\)Department of Physics and Astronomy, University of Waterloo, Waterloo, Ontario N2L 3G1, Canada\\
}

\date{Accepted XXX. Received YYY; in original form ZZZ}

\pubyear{\the\year{}}

\begin{document}
\label{firstpage}
\pagerange{\pageref{firstpage}--\pageref{lastpage}}
\maketitle

\begin{abstract}
Galaxy groups in cluster infall regions are key laboratories for studying ``pre-processing'', whereby the group environment influences galaxy evolution before accretion into the cluster. However, identifying systems in this regime remains challenging due to projection effects and redshift-space distortions near massive clusters. We present a two-stage framework to identify and recover galaxy groups around clusters using mock spectroscopic observations derived from \textsc{TheThreeHundred} cosmological simulations. First, we employ a supervised random forest classifier to identify group central galaxies (GCs) using projected phase-space and stellar mass information. The model achieves a GC completeness of \(\mathcal{C}=78\%\) and a purity of \(\mathcal{P}=89\%\), with many false positives corresponding to genuine GCs that the adopted training selection omits. Stellar mass is the dominant predictive feature, whereas line-of-sight velocity contributes little. Second, we recover group membership around predicted GCs using a friends-of-friends algorithm optimised for cluster infall regions. Adopting a projected linking length of \(0.4\)~Mpc and rejecting outliers with a stellar-mass-calibrated group escape velocity yields a mean completeness of \(78\%\) and mean purity of \(67\%\). Although member purity decreases towards cluster centres because of increasing contamination, the recovered catalogues preserve the overall stellar mass distribution of group members. Our framework provides a practical, statistically controlled method for constructing galaxy group catalogues in cluster environments for future pre-processing studies with wide-field spectroscopic surveys.
\end{abstract}



\section{Introduction}

This paper is a direct follow-up to our previous work \citep{Jordan:2026}, in which we used supervised machine learning to classify galaxies into broad environmental categories in the infall regions around massive galaxy clusters. The full scientific motivation remains unchanged and is presented therein; here, we briefly summarise the key context motivating this study.

Galaxy clusters, the most massive gravitationally bound structures in the Universe, grow hierarchically through mergers and the accretion of galaxies along cosmic filaments and galaxy groups \citep{White:1978, Davis:1985, Springel:2006, Colberg:1999, McGee:2009, Kuchner:2022}. Because galaxy properties depend strongly on their surroundings, dense regions such as groups and clusters predominantly host red, quiescent, early-type galaxies, whereas lower-density environments contain larger populations of blue, star-forming systems \citep{Dressler:1980, Balogh:1998, Lewis:2002, Gomez:2003, Kauffmann:2004}. This dependence is thought to arise from quenching mechanisms including ram-pressure stripping, starvation, repeated high-speed tidal interactions, and internal feedback processes \citep{Gunn:1972, Larson:1980, Moore:1996, Best:2005}. Understanding how these processes shape galaxy evolution, therefore, remains a central problem in extragalactic astronomy.

Galaxy groups are of particular importance because they provide a natural laboratory for studying ``pre-processing'', whereby galaxies may undergo significant evolutionary transformations prior to entering the cluster environment \citep{Balogh:1999, Fujita:2004, Mihos:2004, McGee:2009, Wetzel:2012, Delucia:2012, Dressler:2013, Hou:2014, Haines:2015}. However, identifying groups and substructures in and around massive clusters remains challenging, especially within infall regions where projection effects, redshift-space distortions (RSDs), and the dynamical disruption of infalling systems complicate environmental classification \citep{Haggar:2023}. Traditional approaches have largely relied on spatial or kinematic clustering methods, such as friends-of-friends (FoF) algorithms and Dressler--Shectman-based techniques \citep{Huchra:1982, Dressler:1988, Tempel:2016}, while more recent methods incorporate phase-space information \citep{Serna:1996, Yu:2018, Rios:2021, Monteiro-Oliveira:2022, Piraino-Cerda:2024} or machine learning techniques for filament and cluster identification \citep{Weaver:2023, Angora:2020, Hashimoto:2024}. Despite this progress, robustly recovering discrete galaxy groups and their memberships in dense cluster environments remains difficult.

In \citet{Jordan:2026}, we demonstrated that supervised machine learning models trained on mock observations derived from cosmological simulations can successfully distinguish broad galaxy environments, including cluster and field galaxies, but achieve comparatively poor performance for the overall galaxy group population. This was primarily driven by the comparatively small and imbalanced group population relative to the other environmental classes. Such limitations are problematic for studies of environmental pre-processing, which require the accurate identification of individual group systems and the reliable recovery of their member galaxies.

In this work, we build upon a key result from our original framework: high-mass group galaxies were recovered with comparatively high accuracy. Motivated by this result, we develop a two-stage method to identify galaxy groups in and around massive clusters and recover their memberships. Using mock spectroscopic catalogues derived from \textsc{TheThreeHundred} simulations, we first apply a supervised learning model to identify candidate group central galaxies, then recover group membership using a FoF algorithm tailored to dense cluster environments. This combined approach is designed to produce robust, minimally biased group catalogues in the overdense environments surrounding massive galaxy clusters, making it well-suited to studies of galaxy pre-processing in current and forthcoming wide-field spectroscopic surveys.

The structure of this paper is as follows. Section~\ref{sec:data} describes the simulation data and mock observational catalogues. Section~\ref{sec:GC_identification} presents the machine learning framework used to identify group central galaxies. Section~\ref{sec:fof_group_growing} outlines the FoF recovery method. Finally, Section~\ref{sec:conclusions} summarises the main results and conclusions.

\section{Data}\label{sec:data}

We source our data from \textsc{TheThreeHundred} project \citep{Cui:2018}, which provides hydrodynamical re-simulations of the 324 most massive galaxy clusters identified in the dark matter-only MultiDark Planck 2 simulation (MDPL2: \citealt{Klypin:2016}). MDPL2 evolves the formation of large-scale structure in a \(1~h^{-1}\mathrm{Gpc}\) comoving cube, using cosmological parameters from \cite{Planck_Collaboration:2016}. The simulation contains \(3840^{3}\) dark matter particles, each with a mass of \(1.5 \times 10^{9}~h^{-1}\mathrm{M}_{\odot}\). Dark matter haloes were identified using the \textsc{rockstar} halo finder, and the 324 most massive were selected as targets for zoom re-simulations \citep{Behroozi:2013}.

\textsc{TheThreeHundred} project then re-simulates each of these clusters by centring a \(15~h^{-1}\mathrm{Mpc}\) comoving cube on each cluster halo. Original MDPL2 dark matter particles within this volume are traced back to their origin and split into dark matter and gas particles with masses of \(m_{\mathrm{DM}}=1.27 \times 10^{9}~h^{-1}\mathrm{M}_{\odot}\) and \(m_{\mathrm{gas}}=2.36 \times 10^{8}~h^{-1}\mathrm{M}_{\odot}\), respectively. Low-resolution particles are placed outside the high-resolution region to preserve tidal forces from the surrounding large-scale structure.

The clusters are re-simulated using various hydrodynamical models across 129 snapshots spanning the redshift range \(z\approx17\) to \(z=0\). In this study, we use the \textsc{Gizmo-Simba} run \citep{Cui:2022} at the so-called ``3k'' resolution, corresponding to the mass resolution quoted above. This run employs the meshless finite-mass hydrodynamics solver, \textsc{Gizmo} \citep{Hopkins:2015}, coupled with an updated \textsc{Simba-C} model \citep{Hough:2023} from the \textsc{Simba} galaxy formation model \citep{Dave:2019}.

Throughout this work, we adopt \(h = 0.7\). All simulation quantities originally expressed in \(h\)-dependent units have been converted using this value, such that masses and distances are reported in physical units.

\subsection{Structure Catalogues}\label{subsec:catalogues}

\subsubsection{Halo}\label{subsubsec:halo_catalogues}

The halo catalogues used in this study were generated using Amiga’s Halo Finder (AHF; \citealt{Knollmann:2009}). AHF identifies haloes as spherical overdensities and iteratively removes unbound particles from the outskirts inward until a self-bound structure remains, requiring at least 20 bound particles to retain the halo. For parent haloes hosting substructure, the total halo mass includes all bound subhaloes. Full details are provided in the reference.

We impose that all halo positions and velocities are defined relative to the host cluster halo in both position and velocity space, consistent with the procedure adopted in observational analyses. We further restrict the halo sample to those within \(r_{3\mathrm{D}} \leq 20~\mathrm{Mpc}\) of the cluster centre. This limit serves two purposes: it encompasses the full hydrodynamical re-simulation region of each cluster, and mitigates boundary effects when constructing nearest-neighbour features for the random forest classifier.

We further restrict the halo catalogue to statistically `resolved' systems only, defined by the low-mass turnover in the cluster-stacked halo mass function at \(M_{\mathrm{halo}} \sim 10^{11}~M_{\odot}\). Below this threshold, the halo population becomes incomplete due to mass-resolution effects. Furthermore, although the simulation output provides stellar masses for each halo via \textsc{Gizmo-Simba}, we find that these are systematically overestimated at higher halo masses relative to observational expectations. This is likely because the model includes all stellar particles bound to the halo, including contributions from substructure. In contrast, observational stellar masses are typically defined with respect to the galaxy only. Consequently, following a parallel procedure to the one used in \citep{Jordan:2026}, we instead adopt stellar masses derived using the \textsc{UniverseMachine} framework \citep{Behroozi:2019}, which assigns the stellar mass expected for an observed galaxy based on a halo's peak mass.\footnote{We also tested stellar masses measured within \(2\times r_{\rm half}\) of each halo. This changed the stage 1 performance by only 3--4\%, as the relative ranking of halo stellar masses was largely preserved despite the increase in their absolute values.} Our final halo requirement is that it has a derived stellar mass greater than \(10^{9}~M_{\odot}\).

\subsubsection{Group}\label{subsubsec:group_catalogues}

The group catalogues were constructed from the full AHF halo catalogue outputs at \(z=0\), following the group definition of \cite{Han:2018}. As the catalogues are generated independently at each snapshot, the resulting group systems represent instantaneous configurations and therefore do not explicitly encode the full evolutionary histories of the groups. However, we expect any effects arising from this limitation to be negligible. Within this framework, each group is associated with a dominant host halo to which all member haloes are gravitationally bound. Observationally, this host halo would contain the brightest group galaxy, which we hereafter refer to as the group central (GC). A halo is identified as a group host if it contains at least one lower-mass bound companion. The binding criterion for group membership is defined in Equation~(1) of \cite{Han:2018}, requiring the sum of a candidate member’s kinetic and potential energy to be less than the gravitational potential of the host evaluated at \(2.5\times R_{200}^{\mathrm{host}}\), assuming a Navarro--Frenk--White density profile. Here, \(R_{200}\) denotes the characteristic halo radius enclosing a mean density 200 times the critical density of the Universe at \(z=0\). The adopted boundary of \(2.5\times R_{200}^{\mathrm{host}}\) corresponds approximately to the maximum radial extent of backsplash galaxies \citep{Mamon:2004}.

For ML training, we restrict the group catalogue to scientifically robust group systems satisfying the following conditions:
\begin{equation}\label{eq:science_group_criteria}
\mathrm{Science\,group} \iff
    \begin{cases}
         13.5 \leq \log_{10}(M_{\mathrm{halo}}^{\mathrm{host}}~[M_{\odot}]) \leq 14.5, \\
         \mathrm{Richness} \geq 5, \\
         r_{2\mathrm{D}}^{\mathrm{host}} \leq 12~\mathrm{Mpc}.
    \end{cases}
\end{equation}

The lower group-host halo mass and richness thresholds--where richness is defined to include the host halo--serve to remove low-mass, low-membership systems that would otherwise populate the cluster infall region with observationally faint groups \citep{Tully:2015}. The upper group-host halo mass limit separates group-scale haloes from cluster-scale systems, corresponding approximately to the halo mass of the least massive cluster in the sample, offset by \(\sim0.3\) dex to provide a buffer against classification ambiguity.

The final spatial selection is applied after constructing mock observations by projecting each cluster onto the three principal coordinate planes (\(x\)–\(y\), \(x\)–\(z\), and \(y\)–\(z\)), yielding three independent projections per cluster. Here, \(r_{2\mathrm{D}}^{\mathrm{host}} \equiv r_{2\mathrm{D}}^{\mathrm{GC}}\) denotes the projected separation between the group host halo (i.e.\ the GC) and the cluster centre. In each projection, the simulated regions are free of low-resolution padding particles out to a projected radius of \(12\)~Mpc from the cluster centre, which defines the final scientific boundary in which we train and test. Where a GC lies within this boundary, but some member galaxies lie beyond it, the boundary is expanded to ensure the inclusion of all group member galaxies and thus consistent membership statistics. GCs and their associated member galaxies that fail to satisfy all three selection criteria are flagged as invalid and excluded from the training labels. However, the galaxies themselves are retained within the dataset to preserve the surrounding environmental structure. Changing the scientific boundary would not substantially affect the group-finding procedure itself, as the full \(20\)~Mpc region is retained for training.

The projected selection defines the transverse extent of the sample, while the line-of-sight depth spans \(\pm20\)~Mpc (foreground and background) about the cluster centre. We attempted to reduce interloper contamination using iterative \(3\sigma\) clipping in radial velocity; however, the large cluster masses and resulting Finger-of-God distortions prevent robust elimination of foreground and background galaxies within this volume.

Our final sample comprises 304 of the 324 available clusters, with the remaining 20 excluded due to ongoing binary merger activity. The machine learning dataset is divided into training (60\%), validation (20\%), and testing (20\%) subsets. The distributions of cluster mass and dynamical relaxation state are statistically consistent across all subsets, as verified using Kolmogorov--Smirnov tests with \(p\)-values always above 0.05. As for groups, we have 2,945 in total, distributed as 1767, 580, 598 for the (training, validation, testing) subsets.

Throughout this study, each halo is assumed to correspond to a single galaxy; we therefore use the term `galaxy' onwards.

\section{Stage~1: Group identification}\label{sec:GC_identification}

Our previous investigation \citep{Jordan:2026} employed machine learning to identify galaxies associated with groups infalling into clusters, as well as cluster galaxies and those that are completely unbound. That study demonstrated that random forest (RF) classifiers \citep{Breiman:2001} effectively recover cluster and unbound galaxy populations, but perform less successfully for group galaxies, achieving a completeness of only 30\%, although it achieved a purity of 76\%. It was, however, particularly good at identifying high-stellar-mass group galaxies, particularly GCs, with high completeness (66\%) and purity (87\%). Building on this result, we adopt a two-stage framework in which the RF classifier is first used to identify GC galaxies (Stage~1), followed by the recovery of group membership (Stage~2) using a FoF algorithm in projected space (see Section~\ref{sec:fof_group_growing}).

\subsection{The Group Central Classifier}\label{subsec:GC_classifier}

The GC galaxy label is obtained from the group host status and serves as the ground truth for supervised learning. To identify the GCs in simulated observational parameter space, we train a \texttt{RandomForestClassifier} using the publicly available \texttt{scikit-learn} Python implementation. The RF provides a balance between completeness and purity, while maintaining high purity and model interpretability. The input feature space is equivalent to that used in our previous work, comprising observable phase-space properties and a local stellar-mass surface-density estimator, both designed to capture a varying scale of galaxy overdensities.

Physically, GC galaxies are expected to trace regions of enhanced galaxy density relative to the field population, while remaining distinct from the highest-density cluster cores, which define the centre of the projection. As approximately virialised systems, galaxy groups are characterised by elevated projected spatial densities and comparatively broad line-of-sight velocity distributions, arising from their internal velocity dispersions and peculiar motions.

Therefore, we characterise a target galaxy’s local environment using the relative differences in projected position, line-of-sight velocity, and stellar mass with respect to its \(n^{\mathrm{th}}\) nearest neighbour. We consider the neighbour set \(\mathcal{N} = \{1,2,5,10,20,30,50\}\), thereby probing environments across a range of spatial scales, extending to projected separations of approximately \(\Delta r_{50} \sim 18\)~Mpc for galaxies within the science region (\(r \leq 12\)~Mpc); \(n=1\) corresponds to the nearest neighbouring galaxy. In addition to these neighbour-based quantities, we include the intrinsic properties of the target galaxy itself.

In total, the observable feature space comprises 24 parameters per galaxy, constructed as follows for each galaxy \(i\) where \(n \in \mathcal{N}\):
\begin{description}
    \item[\textbf{Distance-based}:]
    \([r_{2\mathrm{D},i};\, \Delta r_{i,n}]\), corresponding to the projected radial distance from the host cluster and the projected separations to neighbouring galaxies.

    \item[\textbf{Velocity-based}:]
    \([v_{\mathrm{los},i};\, \Delta v_{i,n}]\), corresponding to the line-of-sight velocity relative to the cluster and differences with neighbouring galaxies.

    \item[\textbf{Stellar mass-based}:]
    \([M_{\ast,i};\, \Sigma^\ast_{i,n}]\), corresponding to the target galaxy stellar mass and the local stellar mass surface density. The latter is defined as the total stellar mass of the \(n\) neighbouring galaxies within the projected aperture, divided by the area enclosed by the projected distance to the \(n\)-th nearest neighbour, \(r_{2\mathrm{D},i,n}\). The target galaxy itself is excluded from this sum.
    
    \begin{equation}\label{eqn:mass_density}
        \Sigma^\ast_{i,n} =
        \frac{\sum_{j=1}^{n} m_j}
        {\pi r_{2\mathrm{D},i,n}^2}.
    \end{equation}

\end{description}

We chose not to include additional observable galaxy properties (such as colour, metallicity, or star-formation history) in the feature set. This was to avoid introducing biases in subsequent analyses in which these quantities are studied as functions of the environment. Including them at this stage would lead to circularity, as the environment would then be partially defined by the very properties we aim to analyse independently.

\begin{figure*}
    \centering
    \includegraphics[width=0.78\textwidth]{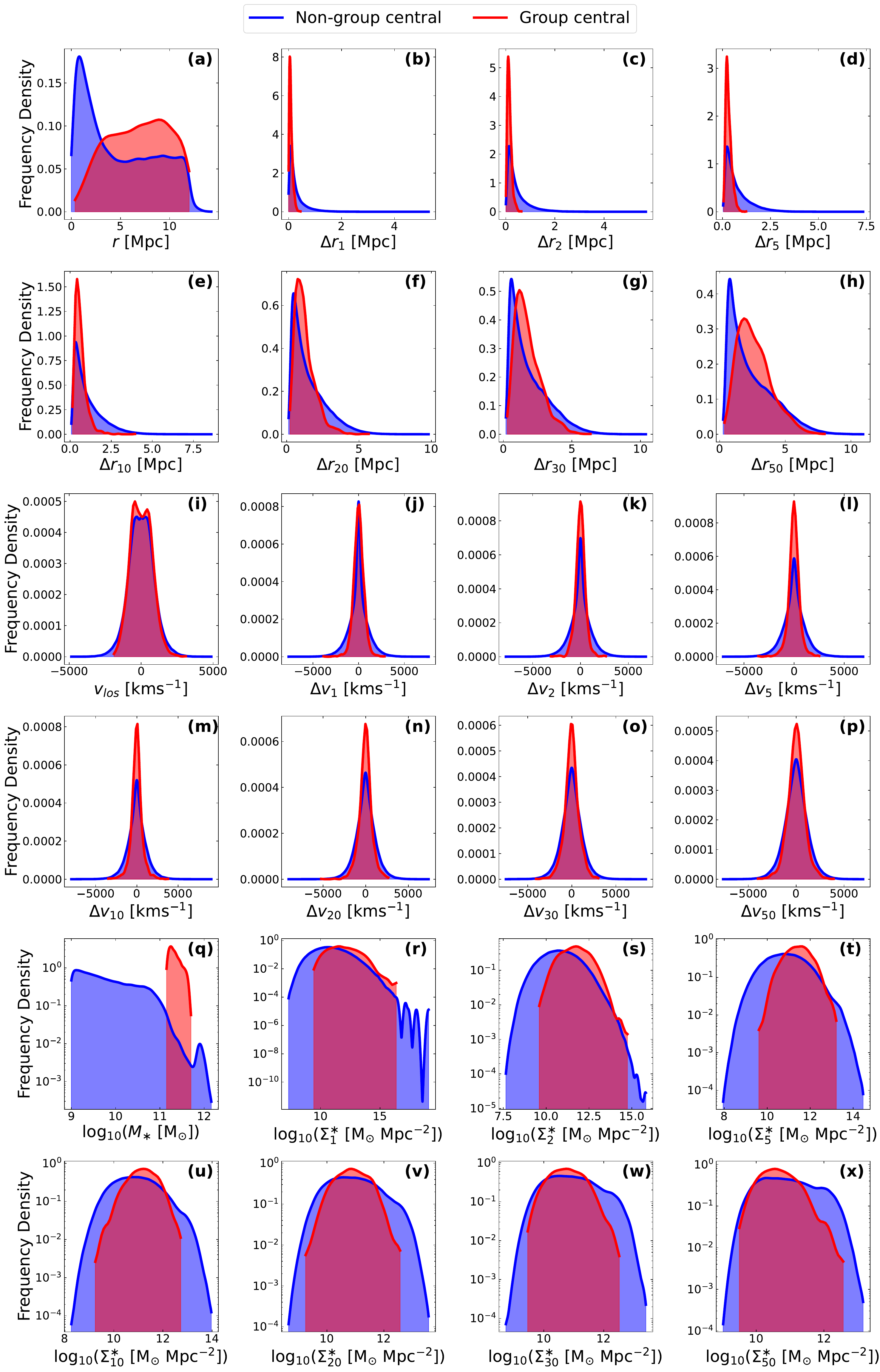}
    \caption{Distributions of the feature space quantities separated by true galaxy class (group central, non-group central). The group central population is shown in red, while the non-group central population is shown in blue. Panels (a)–(h) correspond to the distance-based features, (i)–(p) to the velocity features, and (q)–(x) to the stellar-mass-related features. Within each feature category, panels (a), (i), and (q) show the individual properties of the target galaxy, while the remaining panels show quantities defined relative to neighbouring galaxies. The broad overlap between the group central and non-group central populations in most panels suggests that classification is likely to require information from multiple features rather than any single discriminating quantity.}
    \label{fig:gc_vs_ngc_FS}
\end{figure*}

The resulting feature space distributions for GC and non-group central (NGC) galaxies are shown in Figure~\ref{fig:gc_vs_ngc_FS}. Panels~(a), (i), and (q) correspond to the individual target galaxy properties for the spatial, velocity, and stellar-mass feature categories, respectively. In contrast, the remaining panels show quantities defined relative to neighbouring galaxies and the local environment.

Panel~(a) shows the decline in the GC population towards the cluster core, consistent with the progressive disruption and accretion of infalling groups \citep{Haggar:2023}. The remaining distance-separation-based features exhibit a systematic transition as neighbour order increases. Relative to the NGC population, GC galaxies are characterised by smaller separations to their nearest neighbours, reflecting the compactness of the local group environment. However, this trend begins to reverse at larger neighbour order, marking the scale beyond which the group-scale overdensity signal begins to dissipate. In contrast, the persistent low-separation peak exhibited by the NGC population across all neighbour scales is dominated by the dense cluster environment, which remains significant even at \(n=50\).

The velocity-based features exhibit comparatively weak separation between the GC and NGC populations. In particular, the line-of-sight velocity distribution in panel~(i) displays a characteristic bimodal structure about \(0~\mathrm{km\,s^{-1}}\), consistent with large-scale infall towards the cluster in projection. Beyond this global trend, the GC and NGC populations show substantial overlap in their galaxy--galaxy velocity differences across all neighbour orders. Although the GC distributions are marginally narrower than those of the NGC population, reflecting the larger velocity dispersion of cluster galaxies, the distinction remains weak overall. Collectively, these distributions highlight the limited discriminatory power of the velocity-based features, owing both to the use of only a single observed velocity component and to the additional broadening introduced by RSDs.

Finally, the stellar-mass-related features provide strong and consistent separation between the GC and NGC populations. GC galaxies preferentially occupy the high-stellar-mass regime, as shown in panel~(q). The comparatively small subset of NGC galaxies that exceed the GC stellar-mass distribution is primarily associated with brightest cluster galaxies and with recently accreted group or cluster centrals from past mergers. This distinction between group- and cluster-scale environments is also reflected in the corresponding local mass-density measures, where GC galaxies preferentially trace intermediate overdensities relative to the broader cluster population, while cluster galaxies still dominate the highest-density tail. The gradual shift of the GC density distributions towards lower values at increasing neighbour order additionally reflects the corresponding broadening of the projected separation distributions, as the density estimators become progressively sensitive to scales beyond the compact group environment.

\subsection{Group recovery results}\label{subsec:GC_RF_results}

Following the one-central-per-group definition adopted in the catalogue construction, Stage~1 corresponds to identifying the groups themselves. The following results are therefore interpreted as characterising the recovery of the group population.

\begin{figure*}
    \centering
    \includegraphics[width=1\linewidth]{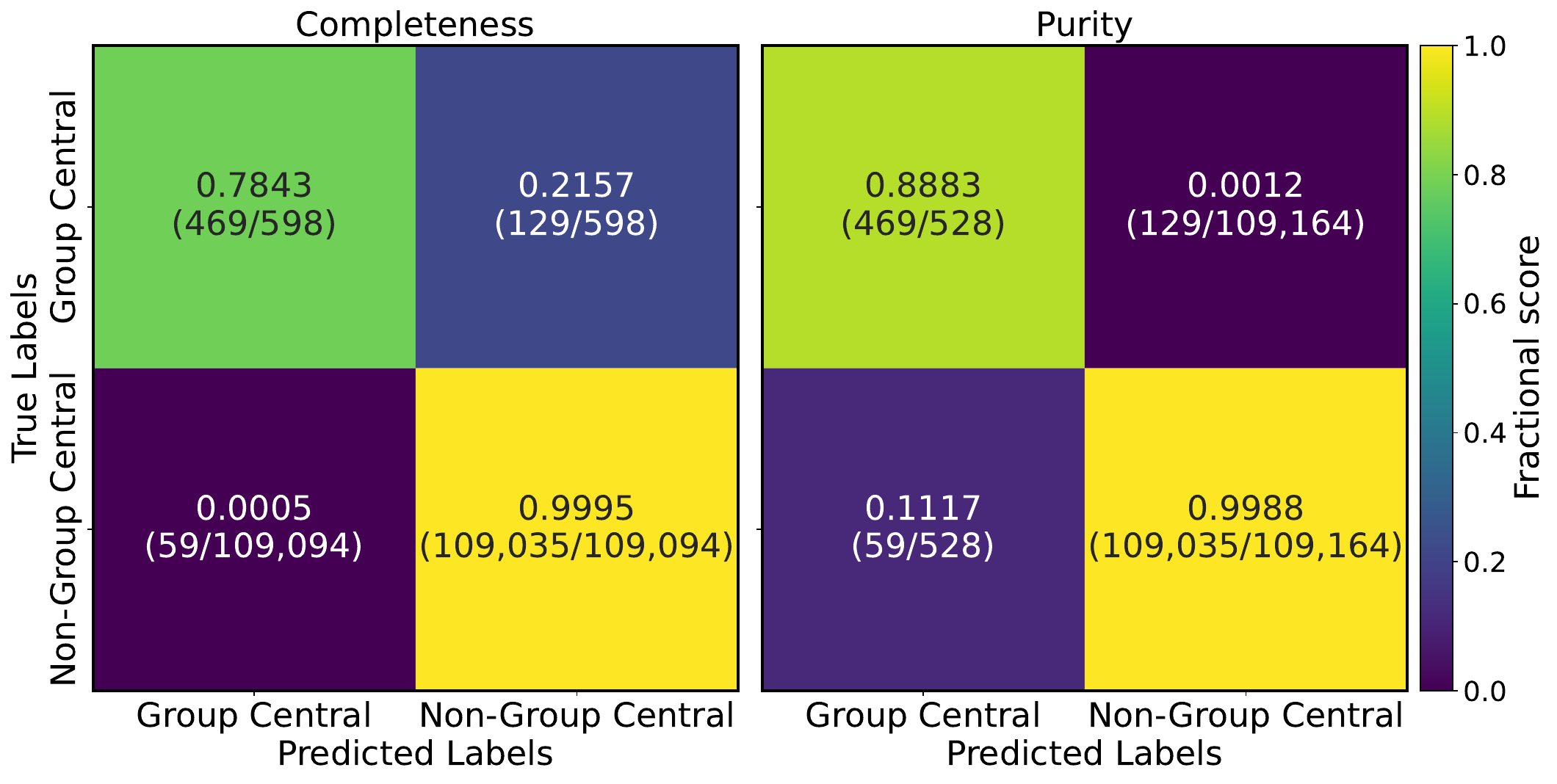}
    \caption{Random Forest classifier confusion matrices evaluated on the unseen cluster test sets (\(N_{\rm clus}=62\)). The left panel is normalised across rows, illustrating the completeness of each true class recovery. In contrast, the right panel is normalised across the columns, showing the purity of the predicted classes.}
    \label{fig:gc_CM}
\end{figure*}

We train a RF classifier on the training set, tune its hyperparameters using the held-out validation set, and generate final predictions for the independent test set. The final RF performance on the test set can be quantified using four prediction outcomes: true positive (TP), where a GC is correctly identified; true negative (TN), where a NGC is correctly rejected; false positive (FP), where a NGC is incorrectly classified as a GC; and false negative (FN), where a true GC is missed. These quantities define the completeness, \(\mathcal{C}\), and purity, \(\mathcal{P}\), metrics,
\begin{equation}
    \mathcal{C} =
    \frac{\mathrm{TP}}
    {\mathrm{TP} + \mathrm{FN}}.
\end{equation}
\begin{equation}
    \mathcal{P} =
    \frac{\mathrm{TP}}
    {\mathrm{TP} + \mathrm{FP}},
\end{equation}
Completeness quantifies the fraction of true GCs successfully recovered, while purity measures the degree of contamination in the predicted sample and, therefore, model reliability. The summary of all RF model predictions on the test galaxies is shown in both confusion matrices in Figure~\ref{fig:gc_CM}.

The left confusion matrix is normalised row-wise, such that the upper-left tile shows that the RF classifier correctly recovers \(78\%\) of true GC galaxies and, therefore, groups. The right-hand confusion matrix is normalised column-wise, indicating that \(89\%\) of the 528 predicted GCs are correctly classified. The remaining \(11\%\) are FPs, corresponding to objects labelled as NGCs in the input catalogue. As discussed later in this section, many of these systems lie near the operational boundary of the group definition rather than constituting actual misclassifications.

\begin{figure*}
    \centering
    \includegraphics[width=0.79\textwidth]{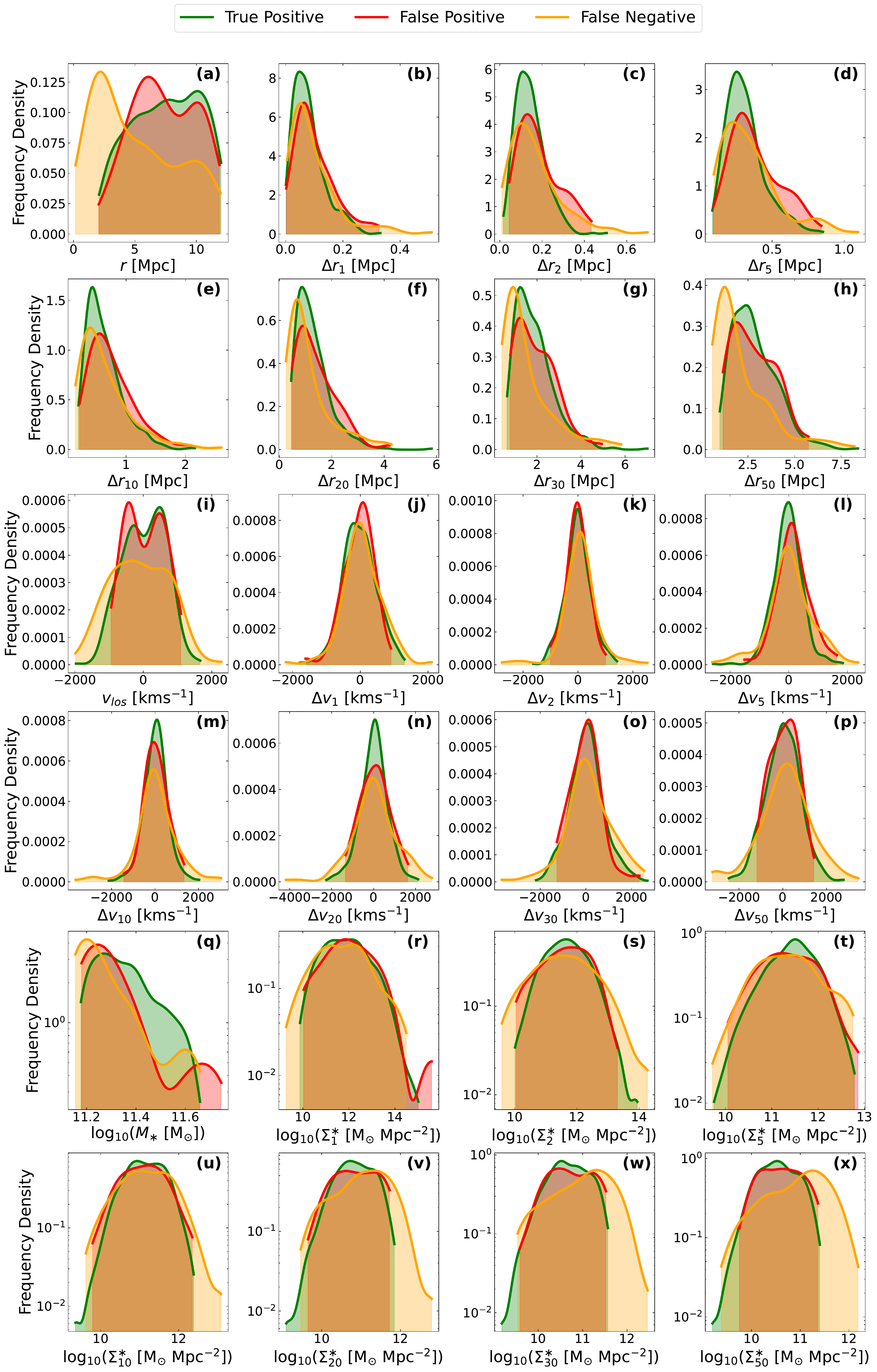}
    \caption{Breakdown of true and random forest-predicted group central galaxy classifications in feature space. Green and orange distributions correspond to true positives and false negatives, respectively, together forming the true group central population shown in Figure~\ref{fig:gc_vs_ngc_FS}. The red distribution shows false positives, i.e.\ galaxies predicted as group central but labelled as non-group central in the catalogue.}
    \label{fig:gc_FS_TP_FP_FN}
\end{figure*}

Overall, GC recovery is strong and consistent with our previous study. However, we briefly investigate the origin of the missing \(22\%\) of groups and the nature of the spurious GC predictions. To this end, we decomposed the predicted GC population by classification outcome across the features used by the RF classifier, as shown in Figure~\ref{fig:gc_FS_TP_FP_FN}.

Overall, the FN GC population predominantly resides in the cluster regime (\(\lesssim 5\)~Mpc) across all feature distributions. In this region, the projected spatial and stellar-mass overdensity signals used to construct the feature space are strongly diluted by the dominant cluster population. At the same time, the intrinsic abundance of distinct group systems is also reduced. These FNs additionally exhibit enhanced line-of-sight velocity separations, consistent with increased RSD in the cluster environment. Excluding the cluster core during either training or evaluation does not materially change model performance, indicating that group systems embedded within or overlapping the cluster core are not recoverable with the current feature set.

In principle, one could try to mitigate this limitation by excising the cluster-dominated region entirely and recomputing the feature space only within the infall regime. However, this introduces a non-trivial dependence on the definition of the cluster boundary, which is itself challenging to determine observationally and would introduce additional systematic uncertainties in any practical application. Moreover, such a cut would introduce new boundary effects analogous to those already present at the sample's outer radial limits. Given these complications, the marginal improvement in classification performance does not justify the additional modelling and observational systematics introduced. With that considered, performance improves substantially at larger cluster-centric radii, particularly within the infall region. The majority of FP predictions follow distributions consistent with the TP population. One likely cause for this is projection effects that place high-mass galaxies in apparent group-like overdensities that are not cleanly separable in feature space.

\begin{figure*}
    \centering
    \includegraphics[width=1\linewidth]{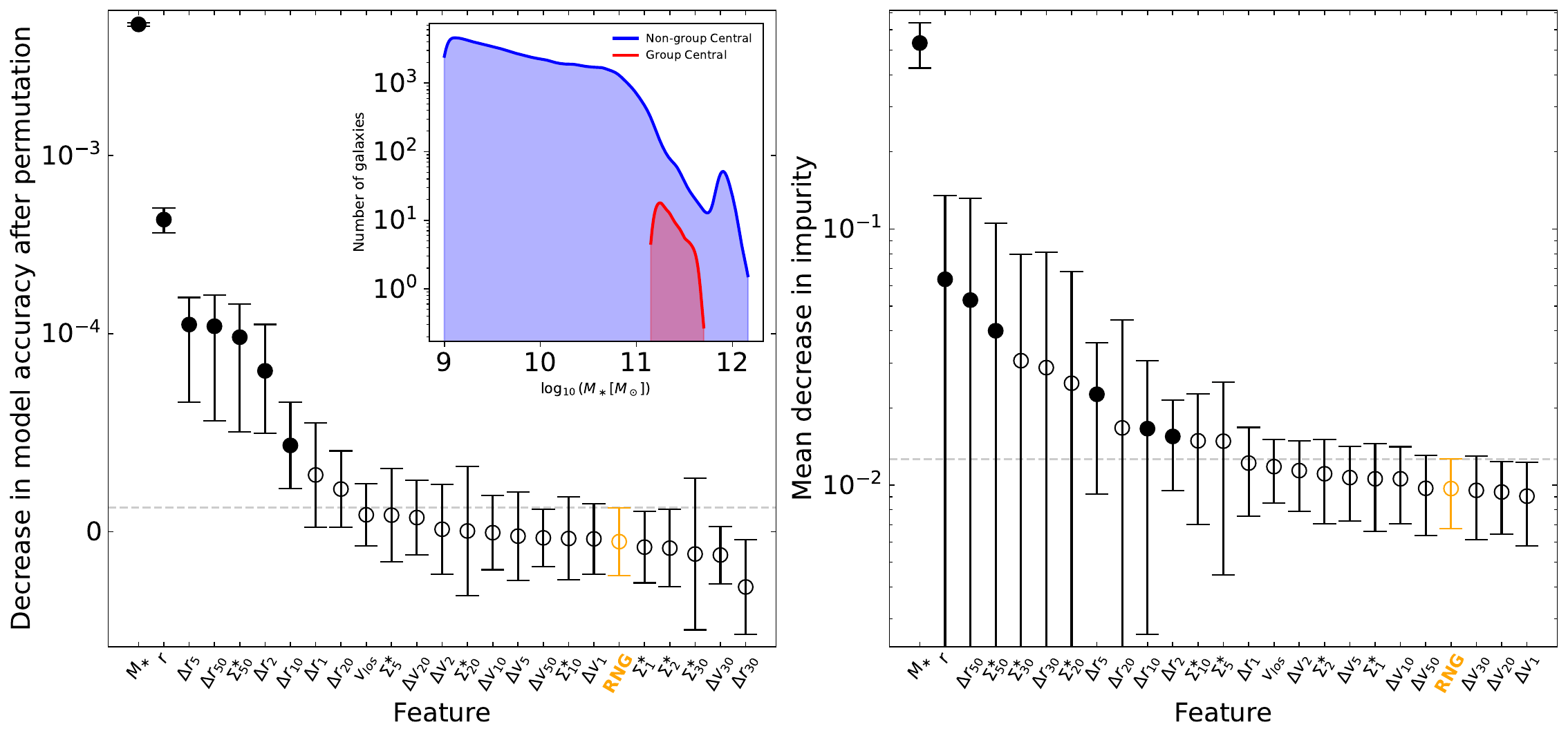}
    \caption{Comparison of feature importance measures for the group central versus non-group central classification problem. \textbf{Left:} Permutation feature importance, ranked in descending order. The decrease in model accuracy was measured over 50 feature permutations; circles and error bars denote the mean and standard deviation, respectively. The inset shows the stellar mass distributions of group central and non-group central galaxies (an unnormalised version of panel~(q) in Figure~\ref{fig:gc_vs_ngc_FS}), highlighting stellar mass as the most informative feature. The orange marker indicates the random-noise baseline, while filled and hollow markers denote features with mean importance above or below the random-noise threshold (grey dashed line), defined as \(+1\sigma\) above the mean noise importance. \textbf{Right:} Mean decrease in impurity feature importance, ranked in descending order. Filled markers indicate features exceeding the random-noise threshold identified by the permutation importance analysis. Circles and error bars denote the mean and standard deviation across all trees in the forest.}
    \label{fig:feature_importance_comparison}
\end{figure*}

Given the feature space structure revealed by the TP, FP, and FN identification, it is instructive to assess which observables retain the greatest discriminatory power in the presence of cluster-driven overlap. In particular, the fact that classification performance is primarily limited by regions of intrinsic class mixing and projection-induced degeneracy suggests that only a subset of features encodes robust separability. We therefore quantify feature relevance using standard importance measures. Permutation importance is a validation-based metric that quantifies the decrease in model performance when the values of a given feature are randomly permuted, thereby destroying its relationship with the target labels while leaving the remaining features unchanged. Mean decrease in impurity, by contrast, is a training-based metric that measures the total reduction in node impurity attributable to each feature over all decision-tree splits, averaged across the forest. For both metrics, we include a random feature generated using a random number generator (RNG) as a baseline for comparison. The resulting importances are shown in Figure~\ref{fig:feature_importance_comparison}.

Although Figure~\ref{fig:feature_importance_comparison} presents an individual importance score for each input feature, these scores should not be interpreted as implying that the features are statistically independent. Rather, they quantify each feature's contribution within the full set of potentially correlated predictors used by the RF. The degree of correlation between the input features is discussed in Appendix~\ref{sec:appendix_FS_correlation}. The stellar mass is consistently the most informative feature for the RF across both importance metrics. This is reflected in the widely different distributions between GC and NGC populations in feature space (see the inset in Figure~\ref{fig:feature_importance_comparison}). Local overdensity indicators and mass-density-related quantities also carry substantial predictive power, indicating that they encode genuine physical information associated with group environments compared to the field and cluster. In contrast, radial velocity-based features contribute the least information, with many exhibiting importance values consistent with the RNG baseline. This is unsurprising given that only a single component of the full three-dimensional velocity is available observationally, compounded by significant RSDs arising from peculiar motions.

Restricting the model to the subset of features whose importances exceed the RNG baseline (i.e.\ the filled points in the permutation importance panel of Figure~\ref{fig:feature_importance_comparison}) increases GC completeness by 4\%, but reduces purity by 3\%. This trade-off indicates that while the most informative features capture the dominant group signal, the remaining features play a complementary role in suppressing FP identifications, thereby refining the final classification boundary. Given that the inclusion of these additional features incurs only a modest computational overhead during dataset generation and model training, we retain the full feature set in subsequent analyses.

\begin{figure}
    \centering
    \includegraphics[width=\linewidth]{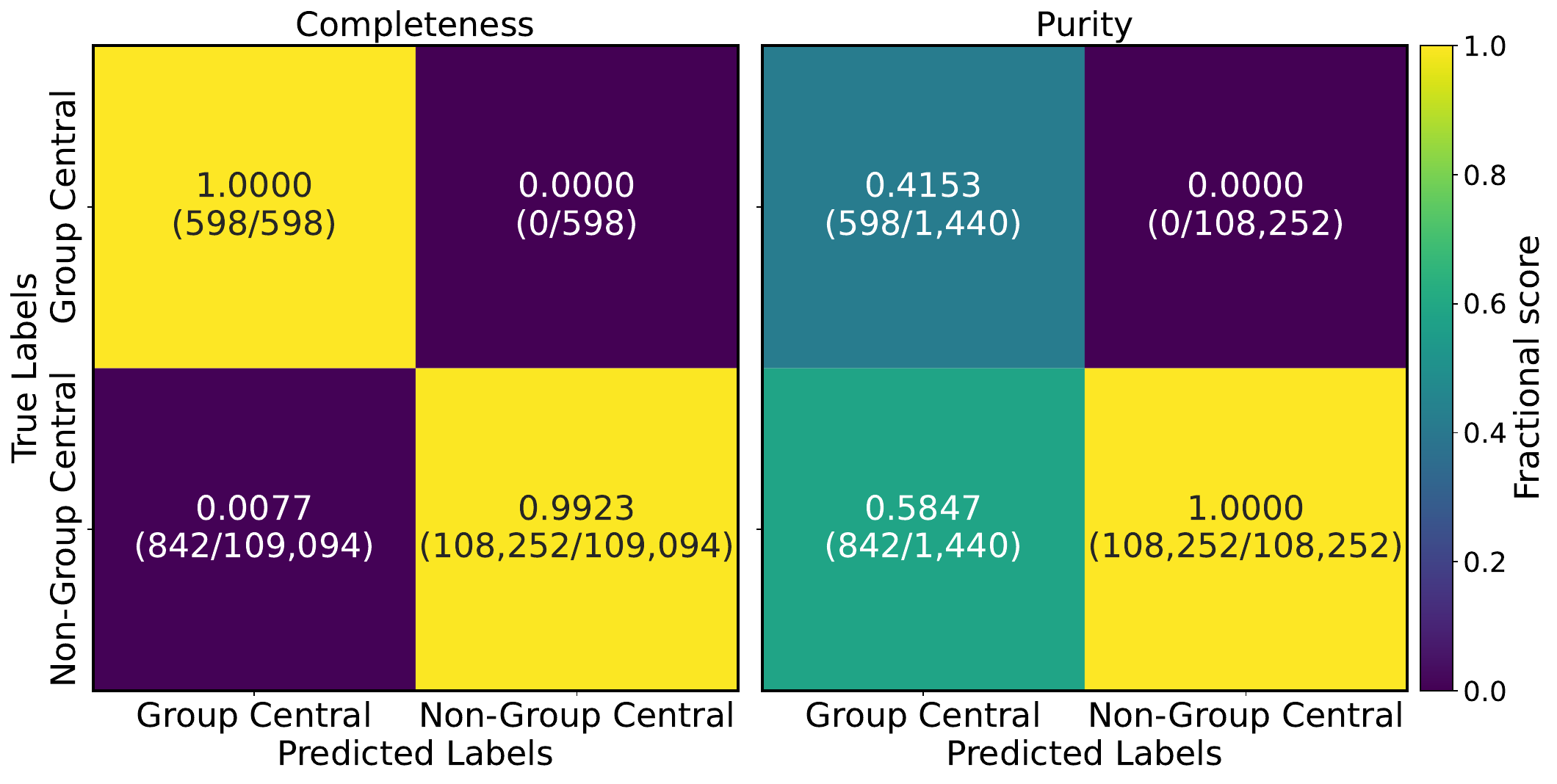}
    \caption{The same confusion matrix configuration as in Figure~\ref{fig:gc_CM}, but using a fixed stellar-mass selection criterion of \(11.15 \leq \log_{10}(M_{\ast}^{\mathrm{GC}}~[M_{\odot}]) \leq 11.70\) in place of the random forest classifier. Although this approach achieves perfect completeness, its purity is too low for practical use.}
    \label{fig:gc_CM_mass_assumption}
\end{figure}

The need for a more sophisticated classifier than a simple stellar-mass threshold is also evident from the contamination introduced by such an approach alone. According to our group catalogues, valid GC galaxies occupy the stellar mass range \(11.15 \leq \log_{10}(M_{\ast}^{\mathrm{GC}}~[M_{\odot}]) \leq 11.70\). If every galaxy within this interval is naively classified as a GC, the resulting confusion matrices shown in Figure~\ref{fig:gc_CM_mass_assumption} are obtained.
Although the GC completeness is, by construction, 100\%, the corresponding contamination fraction reaches 58\%. Such a high FP rate renders the resulting GC catalogue effectively unusable, thereby motivating the need for the higher-dimensional feature space and machine-learning framework adopted in this work.

\subsubsection{Assessing group sample completeness and purity}\label{subsubsec:group_C_&_P}

\begin{figure}
    \centering
    \includegraphics[width=1\linewidth]{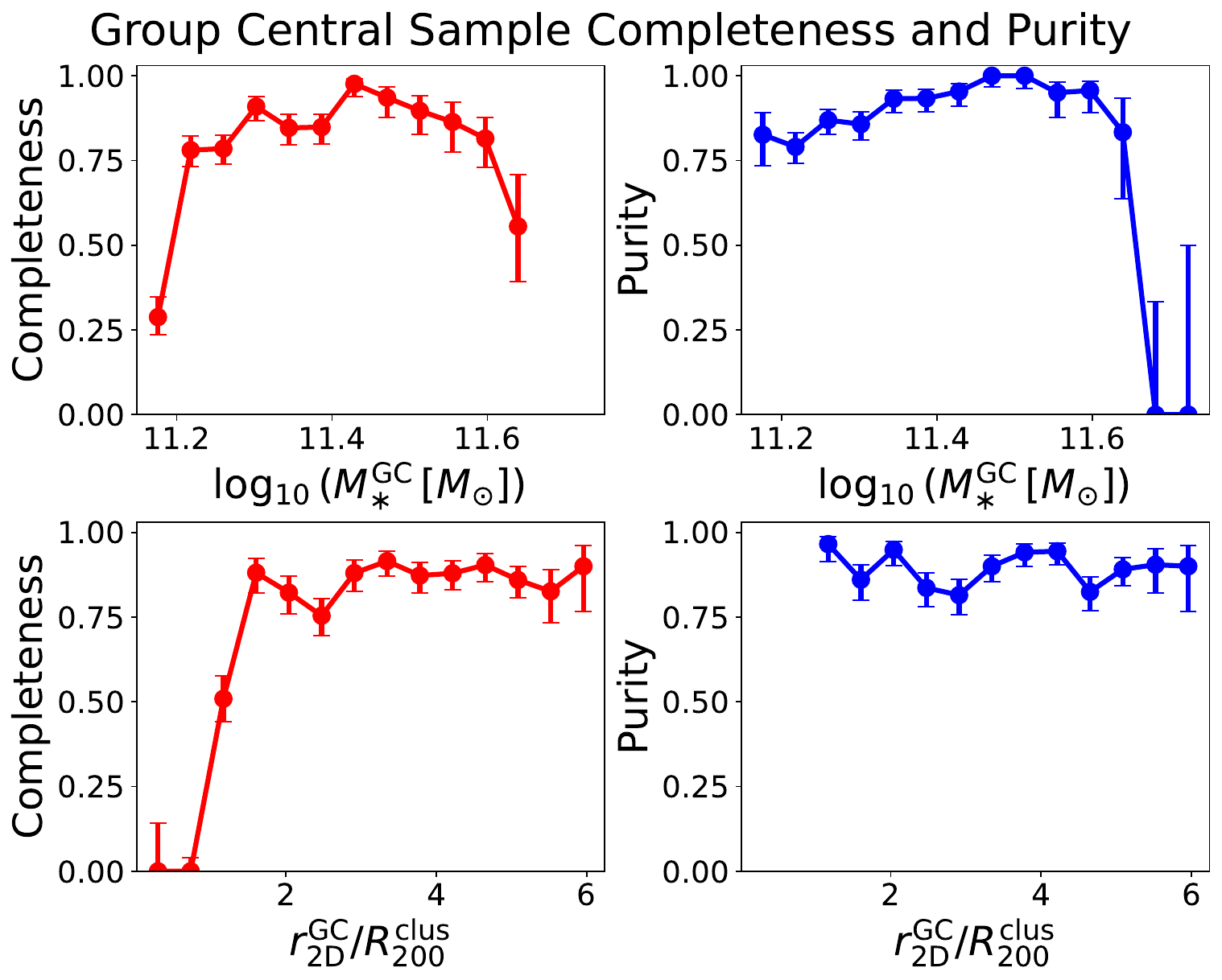}
    \caption{Predicted group central completeness (red) and purity (blue) as a function of group central stellar mass (top row) and cluster-centric distance (in units of \(R_{200}\) of the main cluster; bottom row). Error bars indicate Wilson confidence intervals for the corresponding binomial proportions in each bin.}
    \label{fig:GC_C_P_profiles}
\end{figure}

With these alternative approaches assessed, we return to the full RF model, which serves as the basis for all subsequent results. A breakdown of the GC completeness and purity by group properties reveals several informative trends. Figure~\ref{fig:GC_C_P_profiles} shows how these metrics vary with group mass and projected distance from the host cluster.

The fringe GC stellar mass cases tend to be incomplete due to population statistics at either end of the GC mass function: the low end is dominated by a high proportion of NGCs compared to GCs, and at the high-stellar-mass end, there is simply a low sample size of either type of galaxy. This, combined with the non-linear boundary nature of RF classifiers, leads to these cases being missed more often. Aside from fringe cases, the GC recovery rate performs very well, achieving \(>80\%\) completeness and purity. The two \(\mathcal{P}=0\) data points at high GC stellar mass correspond to FP predictions, with the associated error bars reflecting the limited statistics of this population.

As noted earlier, the projected distance profiles of the model predictions show that groups overlapping with, or merging into, the cluster core are effectively lost. In these regions, there is little identifiable group overdensity signal relative to the cluster background, leading the RF classifier to predict no groups there. Because galaxies act as approximately linear tracers of number density, the projected cluster signal scales in proportion to its substantially larger galaxy population, thereby overwhelming the comparatively weak group contribution near the cluster centre. This produces the observed \(\mathcal{C}\rightarrow0\) behaviour at projected normalised distances of \(r_{2\mathrm{D}}/R_{200}^{\mathrm{clus}}\lesssim2\) in the completeness profile, as well as the corresponding deficiency of data points over the same range in the purity profile. Outside the cluster core, however, the group population is recovered well, with both completeness and purity exceeding \(80\%\).

\subsubsection{Assessing possible group central stellar mass bias}\label{subsubsec:SM_bias}

\begin{figure}
    \centering
    \includegraphics[width=\columnwidth]{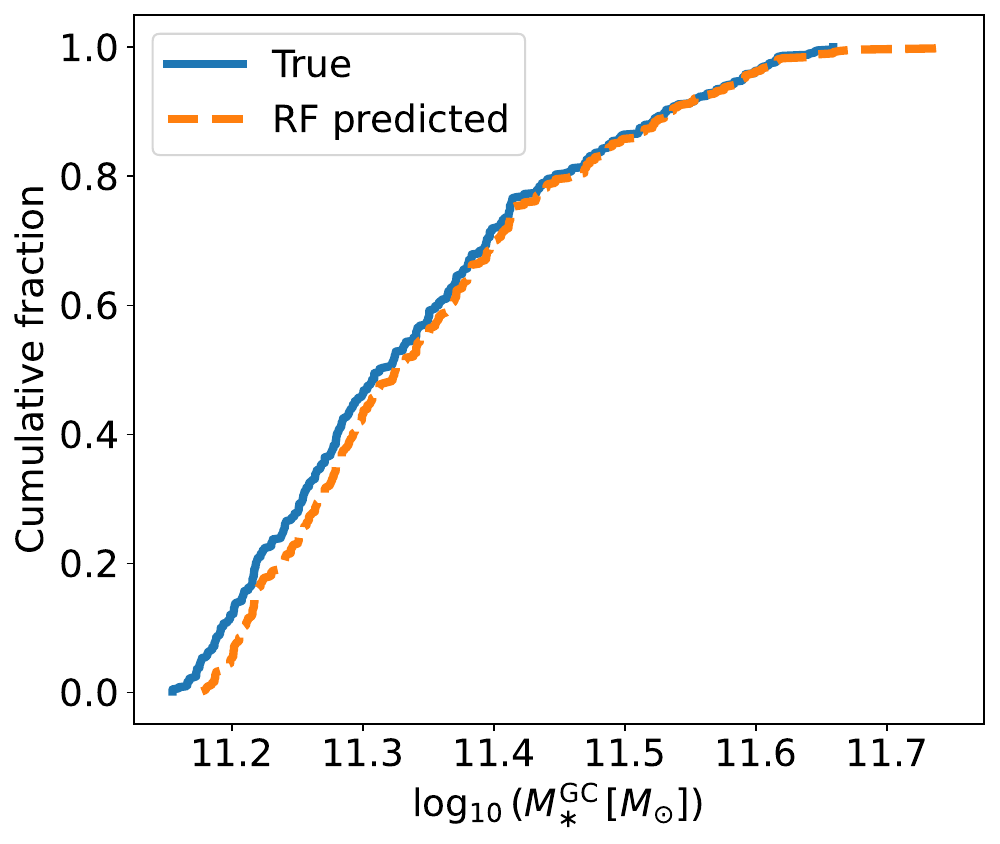}
    \caption{Cumulative stellar mass distribution of true (TP+FN; blue) versus predicted (TP+FP; orange) group central galaxies. A Kolmogorov--Smirnov test yields a \(p\)-value of 0.1, providing no evidence for a significant stellar-mass-dependent bias in the model predictions.}
    \label{fig:gc_sm_bias}
\end{figure}

The final, and arguably most important, test concerns potential bias in the predicted GC stellar mass distribution, which is derived from halo mass and therefore serves as a proxy for group mass. We compare the cumulative stellar mass distributions of the true and predicted GC populations in Figure~\ref{fig:gc_sm_bias}.

To quantify potential bias, we perform a Kolmogorov--Smirnov test between the true and predicted stellar mass distributions, obtaining a \(p\)-value of 0.1. We therefore find no statistically significant evidence of systematic bias in the predicted GC population with respect to stellar mass. Visually, there is a mild deficit of low-mass predicted GCs, although the distributions converge closely above \(\sim10^{11.3}~M_{\odot}\). This suggests that while the classifier may exhibit a mildly reduced sensitivity to the lowest-mass group systems, it does not preferentially bias the recovered population across the stellar mass range overall.

Having established that the recovered GC population is not strongly biased in stellar mass, we now consider the nature of the remaining contaminant population. The FP-predicted GC galaxies occupy the same stellar-mass range as the TP GC population, as well as the general feature space for that matter. Combined with the uniformly low feature importance of the remaining observables, this indicates that no robust decision boundary can separate these systems without degrading overall group recovery performance. In particular, no thresholding scheme can remove these contaminants without a substantial loss of completeness (see appendix~\ref{sec:appendix_RF_thresholding} for details), suggesting that they are not meaningfully separable within the current feature representation. However, when re-evaluated using the physically motivated criteria of Equation~(\ref{eq:science_group_criteria}), these systems are largely consistent with genuine group-associated galaxies.

Of the 59 FP GC galaxies, 24 are NGCs, and 35 are GCs belonging to groups that were subsequently invalidated by our selection criteria. Among the 24 NGC contaminants, 14 remain massive members of existing groups, leaving only 10 clear misclassifications: massive galaxies residing in local projected overdensities but incorrectly identified as centrals. The 35 invalidated-group GCs arise from groups that fail one or more of our selection requirements given by Equation~(\ref{eq:science_group_criteria}): 18 fail the richness threshold, 9 fall below the host halo mass cut, 6 fail both the richness and minimum-mass criteria, and 2 exceed the upper halo mass limit. Although formally classified as FPs, 49 of the 59 cases are associated with genuine group systems. If these cases are distinguished from true misclassifications, the resulting \textit{effective} purity of the predicted GC sample rises to 98\%.

This analysis shows that most of the so-called FPs arise from boundary effects in the group definition rather than intrinsic failures of the classifier. Although relaxing the selection criteria in Equation~(\ref{eq:science_group_criteria}) would extend the valid GC population, it would also broaden the effective target distribution in the GC--NGC feature space (cf.~Figure~\ref{fig:gc_vs_ngc_FS}), thereby reducing the contrast that defines the most informative decision boundaries. The RF classifier would therefore be trained on a less well-separated classification target, likely weakening rather than improving the learned separation.

\section{Stage~2: recovering group membership}\label{sec:fof_group_growing}

Having demonstrated that groups within cluster infall regions can be recovered with high purity, we next identify their individual member galaxies by growing groups around each predicted GC using a FoF algorithm \citep{Huchra:1982}. In conventional extragalactic applications, FoF linking lengths, \(\ell\), are defined as a fraction, \(b\), of the mean inter-particle separation in simulations or the mean projected inter-galaxy separation in observational redshift surveys. This approach identifies overdensities relative to the underlying galaxy distribution. Typical values of the dimensionless linking parameter are \(b \sim 0.2\) for three-dimensional simulations \citep{Davis:1985} and \(b_{\perp} \sim 0.1\) for projected galaxy distributions in redshift surveys \citep{Eke:2004, Tempel:2016}. In this work, we do not apply linking along the line of sight, \(\ell_{\parallel}\), owing to the substantial redshift-space distortions associated with the massive cluster environments under consideration.

Across the full \textsc{TheThreeHundred} sample, the mean projected galaxy separation across the three projected planes is \(\sim 0.3~\mathrm{Mpc}\), reflecting the cluster-dominated environment. Excluding galaxies within \(r_{2\mathrm{D}} < R_{200}^{\mathrm{clus}}\) increases the mean separation to \(\sim 0.4~\mathrm{Mpc}\). The variation in projected galaxy separation with radial distance from the cluster centre is explored in Appendix~\ref{sec:appendix_gal_seps} (Figure~\ref{fig:projected_separation_grad}). As our analysis focuses on the cluster infall region, we use the cluster-excluded mean separation of \(0.4~\mathrm{Mpc}\) to guide our choice of projected linking length.

Preliminary tests showed that the conventional projected linking parameter, \(b_{\perp} \sim 0.1\), was too small for our application. This reflects two key differences from standard FoF implementations. First, our galaxy sample is restricted to projected cluster environments, where the background galaxy density is elevated and spatially non-uniform. Second, group identification is not driven solely by spatial overdensity; instead, the supervised RF predictions provide an initial estimate of each group centre before FoF growth begins. Consequently, the recovered group memberships are highly sensitive to the choice of \(b_{\perp}\). We investigate this dependence in Appendix~\ref{sec:appendix_gal_seps} (Figure~\ref{fig:c_p_vs_bperp}), which shows the effect of varying \(b_{\perp}\) on group recovery. For \(b_{\perp} < 0.75\), corresponding to \(\ell_{\perp} < 0.3~\mathrm{Mpc}\), very few groups are recovered, with the number falling to as few as 112 out of 528 predicted GCs, and completeness remaining below \(30\%\). Conversely, for \(b_{\perp} > 1\), corresponding to \(\ell_{\perp} > 0.4~\mathrm{Mpc}\), group memberships rapidly saturate, while purity declines to approximately \(45\%\). We therefore identify \(0.75 \leq b_{\perp} \leq 1\) as the useful operating range and adopt \(b_{\perp} = 1\), corresponding to a projected linking length of \(\ell_{\perp} = 0.4~\mathrm{Mpc}\). This choice provides a balance between completeness and purity.

To limit group growth to plausible member galaxies, we impose three constraints on candidate membership. First, candidate galaxies must have lower stellar masses than the predicted GC, reflecting the hierarchical stellar-mass ordering assumed in our group identification procedure. Second, candidates must lie within a projected radius of \(2\times R_{200,\mathrm{est}}^{\mathrm{GC}}\), limiting the spatial extent of each group and preventing runaway growth. Here, \(R_{200,\mathrm{est}}^{\mathrm{GC}}\) is estimated from a calibrated relation between GC stellar mass and the host halo radius, \(R_{200}^{\mathrm{AHF}}\), measured using AHF. Details of this calibration are provided in Appendix~\ref{sec:appendix_SM_R200_calibration}. Third, to mitigate contamination by interlopers, we apply a line-of-sight velocity cut rather than linking galaxies along the line of sight. Specifically, we infer the corresponding halo mass, \(M_{200,\mathrm{est}}^{\mathrm{GC}}\), from \(R_{200,\mathrm{est}}^{\mathrm{GC}}\) and use it to calculate the expected escape velocity, \(v_{\mathrm{esc}}\). Candidate galaxies satisfying \(\lvert\Delta v_{\rm los}\rvert > v_{\mathrm{esc}}\), where \(\Delta v_{\rm los}\) is their line-of-sight velocity relative to the predicted GC, are excluded before group growth begins.

Each predicted GC is used to grow a group independently, allowing galaxies to be linked to multiple groups during the initial FoF stage. We subsequently resolve these overlapping memberships by considering the stellar masses and projected distances of the competing group centrals. For each contested galaxy, we first compare the stellar masses of the two most massive candidate GCs, \(M_{\ast,1}^{\mathrm{GC}}\) and \(M_{\ast,2}^{\mathrm{GC}}\), where \(M_{\ast,1}^{\mathrm{GC}} > M_{\ast,2}^{\mathrm{GC}}\). If their relative stellar-mass difference exceeds a specified tolerance, \(\Delta_{\mathrm{tol}} \leq M_{\ast,1}^{\mathrm{GC}}/M_{\ast,2}^{\mathrm{GC}} - 1\), the contested galaxy is assigned to the more massive central. Otherwise, the centrals are treated as competing candidates, and the galaxy is assigned to the closest central in projection. We adopt a tolerance of \(\Delta_{\rm{tol}} = 0.5\) (i.e. 50\% mass difference), to account for typical uncertainties in stellar-mass estimates. Tests varying this tolerance show that the mean completeness and purity change by approximately one percentage point, indicating that the overall recovery performance is relatively insensitive to the adopted value.

If a lower-mass predicted GC is assigned to a more massive GC, the lower-mass central is absorbed into the more massive group's membership, together with any of its other members that satisfy the membership criteria relative to the more massive central. Any remaining galaxies associated with the lower-mass central that are not reassigned to the more massive group are classified as non-group galaxies. This treatment is often physically appropriate when the lower-mass predicted central is not the true central of an independent group. Of the 59 false-positive (FP) predicted GCs, 14 are ultimately identified as members of other groups; in 13 of these cases, the true central is also correctly recovered by the RF classifier.

Overlap resolution is performed iteratively for galaxies contested between 3 or more groups. This process continues until no contested memberships remain. Following overlap resolution, we perform one final FoF pass to reconnect eligible galaxies that may have become disconnected from the group membership network during the reassignment process, while retaining the membership constraints described above.

As a result of the merger procedure, the final group catalogue will be a refined subset of the raw RF predictions presented in section~\ref{subsec:GC_RF_results}.

\subsection{Group recovery results}

\begin{figure*}
    \centering
    \includegraphics[width=1\linewidth]{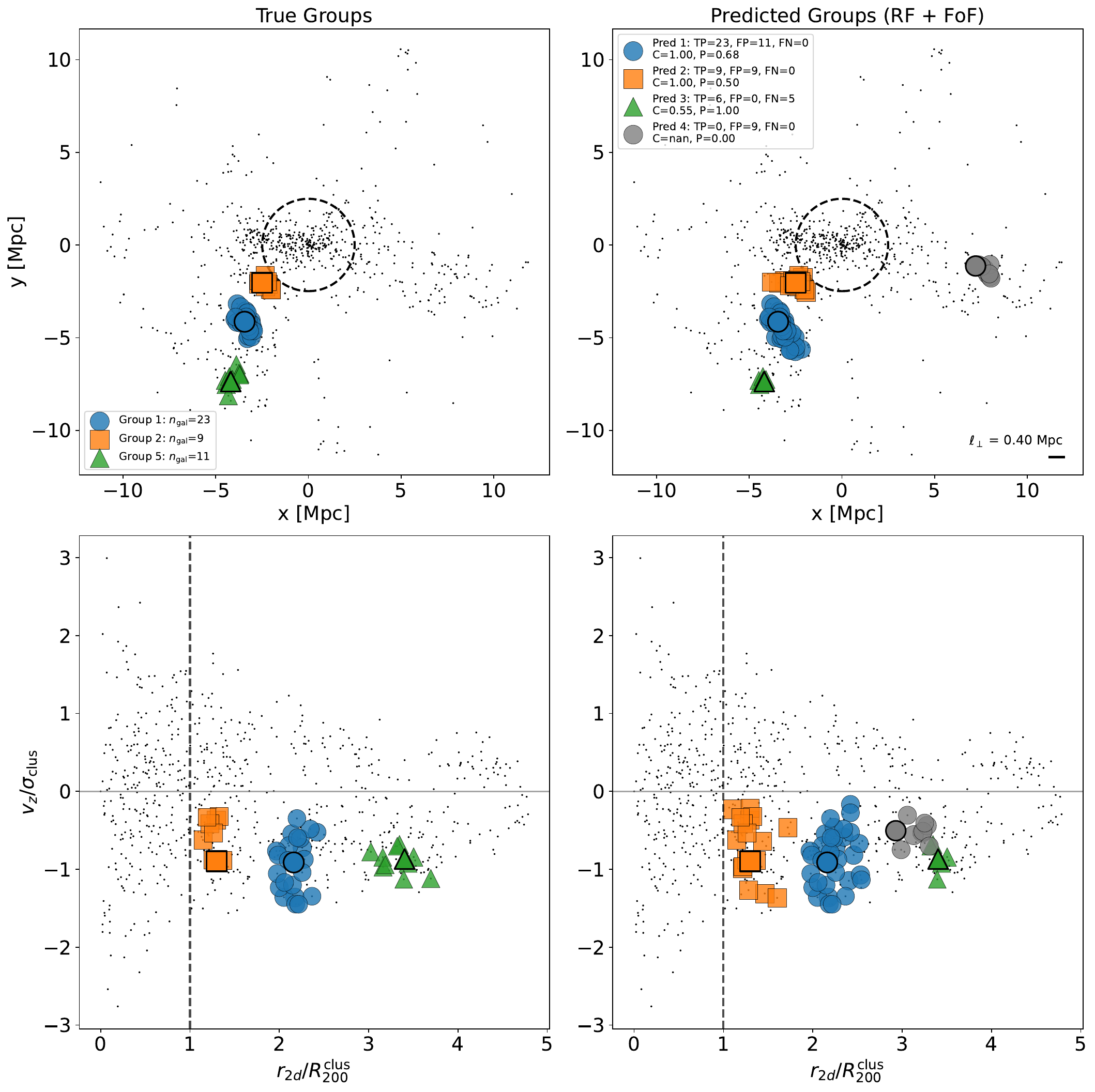}
    \caption{Comparison of the true (\textbf{left column}) and recovered (\textbf{right column}) group populations following the random forest + friends-of-friends group identification procedure. The top row shows the projected sky distribution of galaxies, while the bottom row shows the corresponding projected phase-space distribution. The black dashed circles denote \(1\times R_{200}^{\mathrm{clus}}\). Group central galaxies are shown in bold. Where possible, matched true and recovered groups are assigned the same marker and colour based on agreement between their central galaxy IDs. False positive group predictions are shown as grey circles, while member galaxies that exceed the estimated group escape velocity are crossed out. In this example, the spurious system to the right of the cluster corresponds to a physically associated group in the underlying catalogue. Still, it is excluded from the labelled sample because it does not satisfy the minimum richness criterion.}
    \label{fig:clus_25_fof_example}
\end{figure*}

To illustrate the RF+FoF recovery procedure, Figure~\ref{fig:clus_25_fof_example} presents a side-by-side comparison of the true and recovered group populations for an example test-cluster projection, shown both in the projected sky plane and the corresponding projected phase space. This cluster is selected because it contains a rich group population and includes an example of a spurious recovered group.

This example shows the successful recovery of the three groups located in the lower-left quadrant of the projected cluster environment. In each case, the predicted central galaxy matches the true central exactly, demonstrating that the FoF procedure effectively associates nearby galaxies into coherent systems while avoiding unphysical long-range linking. The grey group immediately to the right of the cluster core is formally invalid, failing the adopted minimum richness criterion of 5 members. Consequently, although the associated GC prediction is formally classified as a FP under our operational group definition, the linked galaxies nevertheless trace a genuine underlying group structure present in the true catalogue.

FN groups are excluded from the remaining statistical analysis. Their impact has already been quantified in Section~\ref{subsec:GC_RF_results}, and they are predominantly located close to the cluster in projection (see inset (a) of Fig.~\ref{fig:gc_FS_TP_FP_FN}). Consequently, applying the FoF algorithm to these systems would cause them to merge into the main cluster, producing artificially enlarged FoF groups that no longer represent physically meaningful structures. FP groups are retained only as sources of contamination; for these systems, completeness is undefined because no corresponding valid true group exists under the adopted selection criteria. Nevertheless, as discussed at the end of Section~\ref{subsec:GC_RF_results}, many of their member galaxies may still trace physically real group-like structures. Consequently, the completeness and purity values presented here should be regarded as conservative estimates of the true recovery performance.

\subsubsection{Assessing group member completeness and purity}\label{subsubsec:group_member_C_&_P}

\begin{figure}
    \centering
    \includegraphics[width=1\linewidth]{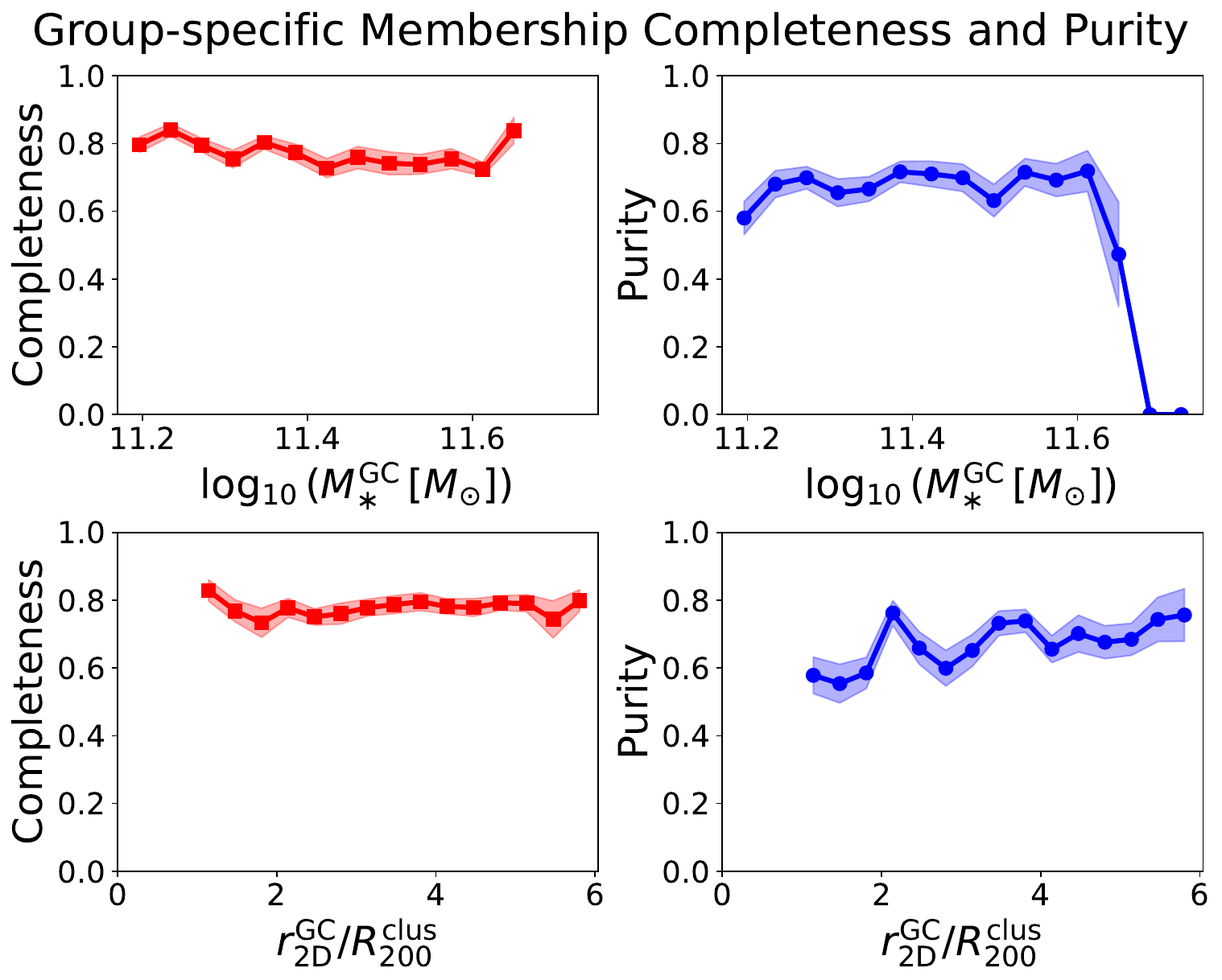}
    \caption{Mean group-specific completeness and purity as functions of group central stellar mass (\textbf{top}) and cluster-centric distance (\textbf{bottom}). Here, ``group-specific'' requires a recovered friends-of-friends member to be assigned to the same group central galaxy as in the true group catalogue. The shaded regions indicate the \(\pm1\sigma\) standard error on the mean. The overall behaviour closely mirrors the trends in Figure~\ref{fig:GC_C_P_profiles}, reflecting the dependence of the friends-of-friends recovery on the initial recovery of group centrals used as seeds for membership growth.}
    \label{fig:Group_C_P_profiles}
\end{figure}

Applying the full two-step RF+FoF procedure to all projected test-clusters yields a mean group-specific completeness and purity of \(\mathcal{C}=78\%\) and \(\mathcal{P}=67\%\), respectively. Here, ``group-specific'' means that a galaxy is counted as correctly recovered only if it is assigned to its true parent group, rather than merely identified as belonging to any group. In practice, this requires the FoF group to be seeded by the GC of the galaxy's true group. The completeness and purity are then computed for each recovered group and averaged across the sample. The recovery metrics represent a substantial improvement over our previous method \citep{Jordan:2026}, particularly in terms of completeness, which was limited to 30\%. We remind the reader that in \cite{Jordan:2026} we were able to identify group galaxies, but not the group they belong to. The explicit recovery of group memberships enables the performance to be examined as a function of group central stellar mass and cluster-centric distance, as shown in Figure~\ref{fig:Group_C_P_profiles}.

While the initial RF GC predictions determine the population of systems available for recovery, the recovered group memberships exhibit additional environmental dependencies. As a function of group central stellar mass (a proxy for total group mass, cf.\ Appendix~\ref{sec:appendix_SM_R200_calibration}), the group-specific completeness, the group-specific completeness remains stable about \(80\%\), indicating that the FoF procedure reliably recovers member galaxies across a broad group mass range. The corresponding purity remains comparatively stable at about \(\sim60\%\), before declining at the highest masses due to contamination from two high-mass FP group centrals.

The radial trends show the same behaviour for completeness, which remains consistently high at \(80\%\) throughout the infall region. In contrast, the group-specific purity declines significantly towards the cluster centre, falling from \(70\%\) at \(5\times R_{200}^{\mathrm{clus}}\) to only \(\sim40\%\) within \(2\times R_{200}^{\mathrm{clus}}\). This behaviour is fully expected and consistent with the findings of our previous study \citep{Jordan:2026}. In dense cluster environments, the projected galaxy separation decreases rapidly, increasing the likelihood that non-group galaxies are linked into the FoF group. Consequently, contamination becomes progressively more severe for groups located closer to the cluster.

Although we apply a group-centric line-of-sight velocity cut to reject obvious interlopers, RSDs still prevent the use of line-of-sight separation as a reliable FoF linking coordinate. Peculiar velocities substantially distort the apparent radial positions of galaxies, blending genuine group members with foreground and background objects that are already difficult to disentangle within the dense cluster environment. We illustrate this effect in Figure~\ref{fig:clus_25_fof_example_side_on} in Appendix~\ref{sec:appendix_los_rsd}, where the intrinsic physical structure of the example cluster along the line-of-sight is shown to be heavily distorted in line-of-sight velocity space. Consequently, group recovery remains based solely on projected separations, with the line-of-sight velocity cut serving only as a first order dynamical consistency check.

\begin{figure}
    \centering
    \includegraphics[width=1\linewidth]{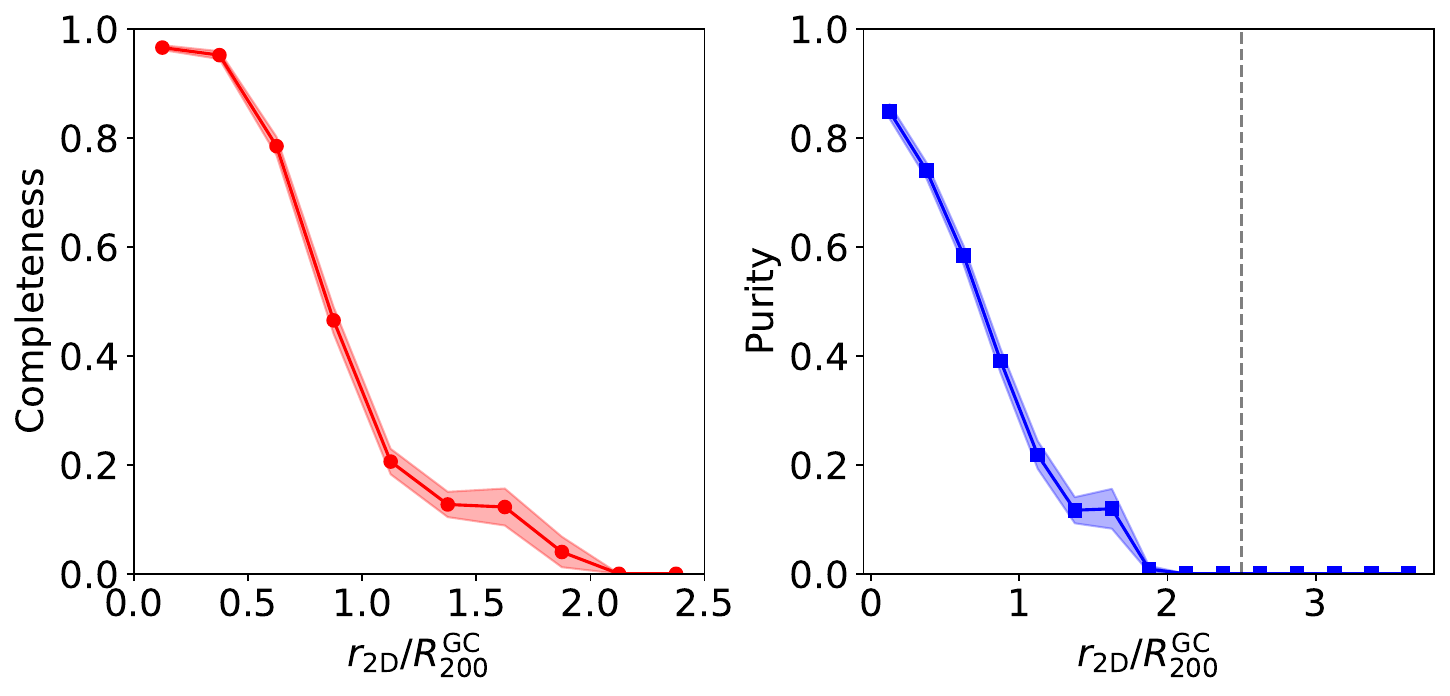}
    \caption{Mean group-centric completeness and purity profiles for the recovered FoF memberships. The shaded regions indicate the \(\pm1\sigma\) standard error on the mean. The black dashed line in the purity panel marks the nominal radial boundary adopted in the reference group catalogue; galaxies linked beyond this radius are therefore guaranteed to contribute as false positives. To mitigate this effect, we impose an additional projected radial truncation based on the empirically calibrated relation between group central stellar mass and \(R_{200}^{\mathrm{GC}}\). False positive groups contribute null profiles to the stacked statistics, thereby systematically suppressing the mean trends.}
    \label{fig:Group_centric_C_P_profiles}
\end{figure}

To quantify the impact of this projection-driven contamination on the recovered memberships, we compute group-centric completeness and purity profiles for each recovered system, then stack and average them across the full sample. These profiles are shown in Figure~\ref{fig:Group_centric_C_P_profiles}.

The stacked profiles reveal a clear radial decline in both group completeness and purity. The decrease in completeness primarily reflects the finite projected linking length used in the FoF procedure, which increasingly fails to recover galaxies at larger group-centric radii, where the intrinsic number density of true group members is already low. Projection effects more fundamentally drive the decline in purity: as the surface density of genuine group members decreases with radius, contamination from unrelated interlopers becomes progressively more significant. Consequently, the outskirts of recovered groups become increasingly difficult to distinguish from the surrounding cluster environment in projected phase space. This behaviour motivates truncating the linking algorithm (cf.\ section~\ref{sec:fof_group_growing}), particularly in regions close to the cluster.

\subsubsection{Assessing possible group member stellar mass bias}\label{subsubsec:group_SM_bias}

\begin{figure*}
    \centering
    \includegraphics[width=1\linewidth]{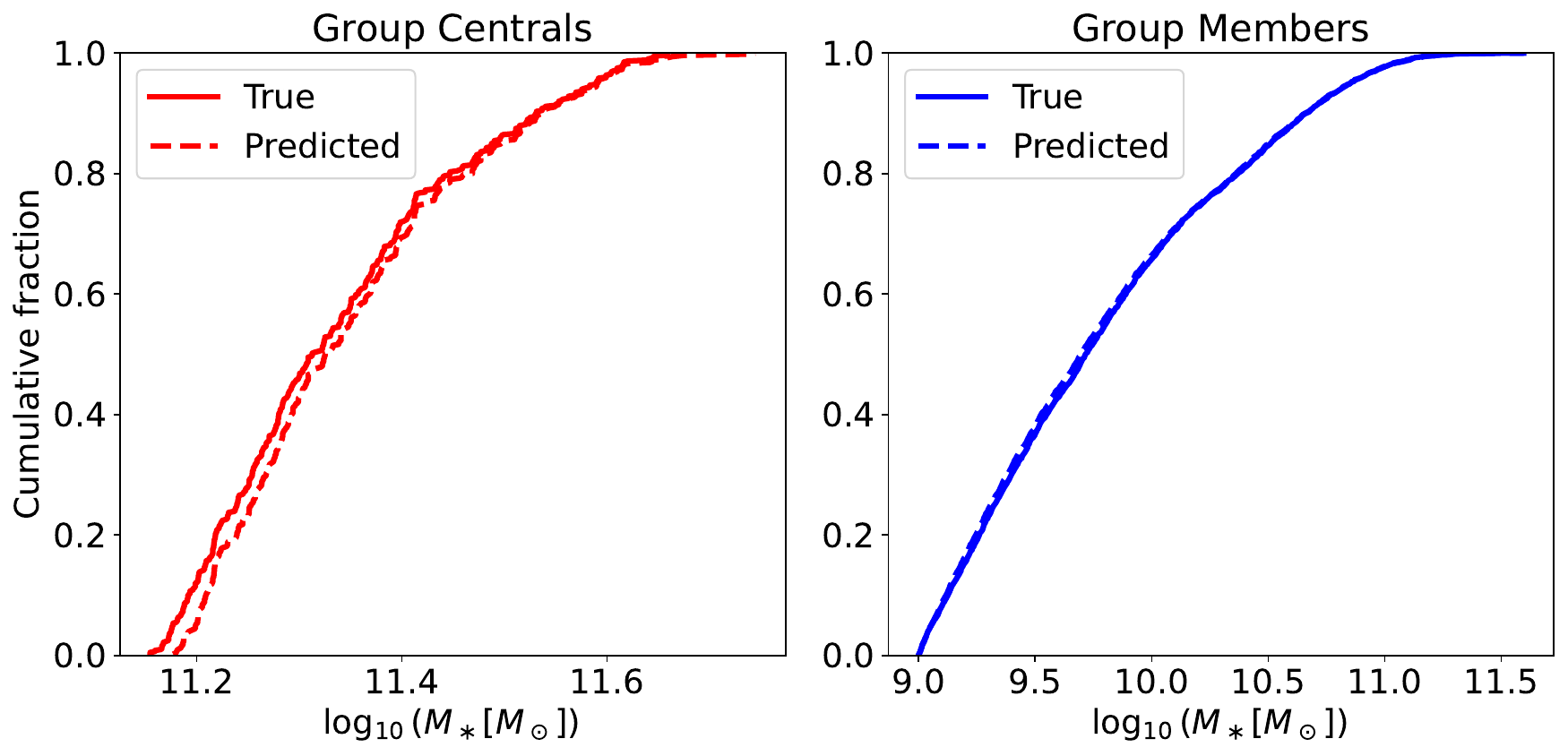}
    \caption{The cumulative stellar mass fraction distribution for the true (solid line) and predicted (dashed line) group central (\textbf{left}) and group member (\textbf{right}) populations.}
    \label{fig:FoF_group_bias}
\end{figure*}

Finally, as in the GC analysis, we assess potential stellar-mass biases in the recovered GC and group-member populations. This is essential for studies aiming to construct representative samples of group galaxies and to robustly infer environmental trends, since any mass-dependent selection effects would directly bias inferred scaling relations and other statistical properties of the selected group galaxy sample. The corresponding cumulative stellar mass fraction distributions are shown in Figure~\ref{fig:FoF_group_bias}.

During FoF growth, 1 GC is not linked to any members, and 12 are absorbed into more massive systems according to our merging prescription. As a result, the final predicted GC stellar mass distribution differs slightly from that shown in Figure~\ref{fig:gc_sm_bias}.

Importantly, however, the recovered member population remains effectively unbiased with respect to the true group-member stellar mass distribution across the full mass range. This arises from two competing effects: the loss of true members due to the misclassification of 22\% of true GCs as NGCs in Stage~1, and a compensating contribution from contaminant galaxies. Both effects are independent of the galaxies' stellar mass.

Crucially, a substantial fraction of these “contaminant” group members are only labelled as FPs due to the construction of the training labels. Specifically, they belong to genuine groups in the simulation ground-truth catalogue, but those groups are removed during pre-processing (Section~\ref{subsubsec:group_catalogues}) according to the criteria in Equation~\ref{eq:science_group_criteria}. When the corresponding GCs are still recovered in Stage~1, and their memberships are subsequently reconstructed in Stage~2, galaxies from these systems are counted as FPs despite tracing genuine group structure in the simulation.

Given the inherent difficulty of refining group membership in projection, this represents a very favourable outcome for downstream analyses. It implies that, while individual group assignments may be imperfect, the selected galaxy population remains statistically representative of the underlying group-galaxy distribution, thereby minimising mass-dependent selection biases in inferred environmental trends.

\subsection{Application to observational surveys}
\label{sec:observational_applications}

The framework developed here is motivated by potential applications to spectroscopic surveys, including the Weave Wide Field Cluster Survey (WWFCS) \citep{Jin:2024} and the Chilean Cluster Galaxy Evolution Survey (CHANCES) \citep{Sifon:2025}. Previous group-finding methods demonstrate that high recovery rates can be achieved in mock redshift surveys. For example, the halo-based method of \citet{Yang:2005} achieves approximately \(90\%\) member completeness with \(20\%\) contamination, while \citet{Wang:2020} recover more than \(90\%\) of true groups above \(M_{\mathrm{h}}\gtrsim10^{12}\,h^{-1}\mathrm{M}_{\odot}\), with contamination below \(10\%\) and halo-mass scatter below \(0.25\) dex. The conventional FoF method used to construct the 2PIGG catalogue also recovers the expected group members, although approximately \(40\%\) of the assigned members are interlopers \citep{Eke:2004}. These results provide useful context for our work, but direct comparisons are limited by differences in group definitions, selection functions, environments, and performance metrics.

A particularly relevant methodological comparison is provided by \citet{Ma:2025}, who first identify candidate group centrals and subsequently recover group memberships using a neural-network framework. Their method achieves group completeness and purity above \(90\%\) across \(M_{\mathrm{h}}\sim10^{11}\text{--}10^{15}\,h^{-1}\mathrm{M}_{\odot}\) in mock catalogues based on the Millennium Simulation and is subsequently applied to SDSS DR13 \citep{Ma_a:2025}. The method is also evaluated using the independent TNG300 hydrodynamical simulation \citep{Ma:2025}. This work illustrates the potential of central-first machine-learning approaches for observational group catalogues. However, its reported performance is not directly comparable to ours because we specifically target groups in the infall regions of massive clusters, where projection effects and the cluster velocity field complicate group identification. In our framework, Stage~1 achieves \(78\%\) completeness and \(89\%\) purity in identifying group centrals. Stage~2 achieves mean group-specific membership completeness and purity of \(78\%\) and \(67\%\), respectively, averaged over detected groups. These Stage~2 metrics quantify the recovery of individual group members within detected groups, rather than the completeness and purity of the overall group catalogue.

The difficulty of identifying substructure in cluster infall regions is also evident in our previous work \citep{Jordan:2026}, which achieves \(30\%\) completeness and \(76\%\) purity when classifying group galaxies across the full sample, increasing to \(40\%\) and \(80\%\), respectively, beyond \(R_{200}\). Similarly, \citet{Cornwell:2024} find that cosmic-web nodes recover \(68\%\) of simulated groups with \(56\%\) purity in three dimensions. However, their method identifies groups indirectly through the cosmic web rather than by recovering individual group members. Together, these studies highlight the challenges of identifying groups in cluster infall regions and motivate our two-stage approach, which combines group-central classification with the subsequent recovery of group membership.

Applying our framework to observational data will require survey-specific validation and may require recalibration. Although the RF uses relatively simple features that can be measured in spectroscopic surveys, stellar-mass uncertainties and spectroscopic incompleteness may alter their distributions, local density estimates, and the ranking of candidate GCs. The underlying FoF procedure in Stage~2 should be more directly transferable because it uses projected positions and line-of-sight velocities, but incomplete sampling may reduce FoF connectivity and increase group incompleteness. Uncertainties in galaxy properties and survey selection effects may also necessitate recalibration of the linking parameters and membership criteria. We therefore recommend evaluating both stages using realistic mock observations that incorporate the target survey's selection function, sampling incompleteness, and measurement uncertainties. These tests would establish whether the existing RF and FoF parameters remain suitable or whether retraining and recalibration are needed. Although retraining the RF may be necessary to accommodate differences between simulated and observed feature distributions, the computational cost of training is low, making retraining a practical step when adapting the framework to different surveys. The mock-observation strategy developed for WWFCS using \textsc{TheThreeHundred} simulations by \citet{Cornwell:2022} provides a relevant precedent. Comparisons with independent observational group catalogues could provide further validation, although such comparisons cannot generally establish the true membership of individual groups directly.

\section{Conclusions}\label{sec:conclusions}

Galaxy evolution is strongly dependent on its surroundings, collectively called the environment, with galaxies exhibiting markedly different properties across the field, group, and cluster regimes. Clusters and their surrounding regions are therefore uniquely important laboratories for environmental studies, as they simultaneously host galaxies spanning a wide range of environments, from the field to filaments, groups, and the clusters themselves. In particular, the cluster infall region contains galaxies transforming prior to their accretion into the cluster, a process commonly referred to as \textit{pre-processing}. Identifying galaxy groups in these environments is therefore essential for disentangling the relative influence of group- and cluster-scale environmental effects. However, this remains challenging in observations due to projection effects, redshift-space distortions, and the progressive tidal disruption of groups as they approach the cluster potential.

In this work, we developed a two-stage framework to identify galaxy groups within the infall regions of massive clusters, motivated by future applications to wide-field spectroscopic surveys such as WWFCS \citep{Jin:2024} and CHANCES \citep{Sifon:2025}. Our cluster data are drawn from the \textsc{TheThreeHundred} cosmological simulations \citep{Cui:2018}, together with halo \citep{Knollmann:2009} and group halo catalogues \citep{Han:2018, Haggar:2023} constructed from the full three-dimensional simulation information at \(z=0\). Within these catalogues, each galaxy group is associated with a unique host halo designated as the group central (GC), which contains the brightest group galaxy.

We previously \citep{Jordan:2026} attempted to solve this problem using a single three-class machine learning classifier (\textit{cluster}, \textit{group}, and \textit{unbound} galaxies). Although this approach achieved high purity (\(\mathcal{P}=76\%\)) in the recovered group galaxy population, the completeness remained low (\(\mathcal{C}=30\%\)), primarily due to class imbalance during model training -- the group galaxies are a very small minority in the galaxy population. To overcome these limitations, we reformulated the problem as a sequential pipeline that decouples GC identification from group membership recovery, similar to the procedure in \cite{Ma:2025}.

In the first stage, we trained a random forest (RF) classifier to identify GCs using galaxy stellar mass and projected local phase-space information, including projected galaxy–galaxy separations, relative radial velocities, and surface mass density estimates. Our main conclusions from this stage are as follows:
\begin{enumerate}
    \item The RF model recovers a GC sample with completeness \(\mathcal{C}=78\%\) and purity \(\mathcal{P}=89\%\). However, many nominal false positive predictions correspond either to genuine GCs excluded during the science pre-processing stage or to massive member galaxies belonging to valid groups that are subsequently absorbed into the correct system during Stage~2. Accounting for these cases increases the effective predicted group purity to \(\mathcal{P}_{\mathrm{eff}}=98\%\).

    \item The most powerful feature for GC identification is galaxy stellar mass. This reflects the fact that GCs preferentially occupy a relatively narrow high-mass regime immediately below the brightest cluster galaxy population. Projected cluster-centric distance also contributes significant predictive power by separating cluster and non-cluster populations. The next most informative features are projected galaxy--galaxy separations and local surface mass density estimates, both of which trace the intermediate overdensity characteristic of galaxy groups. However, this signal becomes increasingly diluted near the cluster due to severe projection effects.

    \item In contrast, line-of-sight velocity contributes minimally to classification performance. This is consistent with observational limitations, where only one component of the true galaxy velocity vector is measurable. In dense environments, boosted peculiar velocities generate strong redshift-space distortion signatures, including the well-known Finger-of-God effect, substantially reducing the discriminatory power of projected velocity information.

    \item Group recovery remains stable as a function of projected cluster-centric distance outside \(2\times R_{200}^{\mathrm{clus}}(\sim5\)~Mpc), with both completeness and purity typically lying between \(80\%\) and \(90\%\). Similar trends are observed across group mass, although recovery declines modestly at the extreme mass limits due to the boundary behaviour of RF classifiers and the underlying population statistics. At low stellar masses, non-GCs vastly outnumber true GCs, making classification increasingly difficult, while at the high-mass end, the intrinsic scarcity of galaxies limits the available training population.

    \item We observe only a very mild bias against low-stellar-mass GCs, with no statistically significant evidence that this effect is sufficient to impact subsequent scientific analyses meaningfully.
\end{enumerate}

In the second stage of our method, we recover group membership around each predicted GC using a friends-of-friends (FoF) algorithm optimised for cluster infall environments. We adopt a fiducial projected linking length of \(0.4\)~Mpc and limit the linking extent to twice the estimated group \(R_{200}\), inferred from the GC stellar mass. Linked group members must be less massive than their host and within the estimated escape velocity. Our conclusions from this stage are as follows:
\begin{enumerate}
    \item The FoF recovery yields statistically robust group reconstructions, with mean group-specific completeness of \(78\%\) and purity of \(67\%\). Here, group-specific metrics require members to be assigned to their true GC and are computed per group before averaging.

    \item These performance metrics are broadly stable with respect to group central stellar mass, while completeness also shows little dependence beyond \(2\times R_{200}^{\mathrm{clus}}\). In contrast, purity declines from \(\sim70\%\) at \(5\times R_{200}^{\mathrm{clus}}\) to \(\sim40\%\) at \(2\times R_{200}^{\mathrm{clus}}\), driven by the increasing density of contaminant galaxies in the cluster environment.

    \item The completeness and purity estimates should be interpreted with care, as they differ between the Stage~1 and Stage~2 selections. In particular, Stage~1 metrics are computed for the overall group sample, whereas Stage~2 metrics are evaluated on the galaxy membership of the predicted groups. The adopted science-based validity criteria in Equation~(\ref{eq:science_group_criteria}) can exclude systems that are otherwise physically associated, including groups that fall below the minimum required number of galaxies or whose host halo masses lie outside the permitted range. As a result, the estimates in Stage~2 are conservative with respect to the underlying physically linked population.

    \item Crucially, the recovered group galaxy catalogues remain largely unbiased with respect to the stellar masses of member galaxies. This is essential for downstream analyses, where preserving the statistical properties of galaxy populations is often more important than achieving perfect membership recovery.
\end{enumerate}

Additional challenges are expected when applying this framework to real observational data; however, cosmological simulations such as those used in this work have been shown to translate robustly to realistic mock observations. Building on this, the group-finding methodology presented here will be applied to spectroscopic catalogues in a future study.

The method introduced in this work represents a significant improvement over our previous approach \citep{Jordan:2026}. By combining high-purity GC identification with FoF membership recovery, it provides a statistically controlled and practically robust framework for constructing galaxy group catalogues in cluster environments. This, in turn, offers a powerful tool for probing the environmental processes that shape galaxy evolution prior to cluster accretion.

\section*{Acknowledgements}

This work was supported by the School of Physics and Astronomy at the University of Nottingham. MEG, AAS, FRP, and SPB acknowledge financial support from the UK Science and Technology Facilities Council (STFC; grant ref ST/X000982/1).

We acknowledge access to the theoretically modelled galaxy cluster data via The Three Hundred (\href{https://the300-project.org}{https://the300-project.org}) collaboration. The simulations used in this paper have been performed in the MareNostrum Supercomputer at the Barcelona Super-computing Center, thanks to CPU time granted by the Red Espa\^nola de Supercomputaci\'{o}n. As part of The Three Hundred project, this work has received financial support from the European Union’s Horizon 2020 Research and Innovation programme under the Marie Skłodowska-Curie grant agreement number 734374, the LACEGAL project. 

For the purpose of open access, the authors have applied a Creative Commons attribution (CC BY) licence to any Author Accepted Manuscript version arising.

The authors contributed as follows: RJ, MEG, and AAS formed the core team. RH and FRP provided data products as well as technical advice on the data. SPB provided expert advice on the machine learning methodology. RJ analysed the data, produced the plots, and wrote the paper with contributions from MEG, AAS, FRP, RH, and SPB.

\section*{Data Availability}

Data available on request to \textsc{TheThreeHundred} collaboration:
\href{https://www.nottingham.ac.uk/astronomy/The300/index.php}{https://www.nottingham.ac.uk/astronomy/The300/index.php}


\bibliographystyle{mnras}
\bibliography{bibliography}



\appendix

\section{Feature space correlation}\label{sec:appendix_FS_correlation}

\begin{figure*}
    \centering
    \includegraphics[width=1\linewidth]{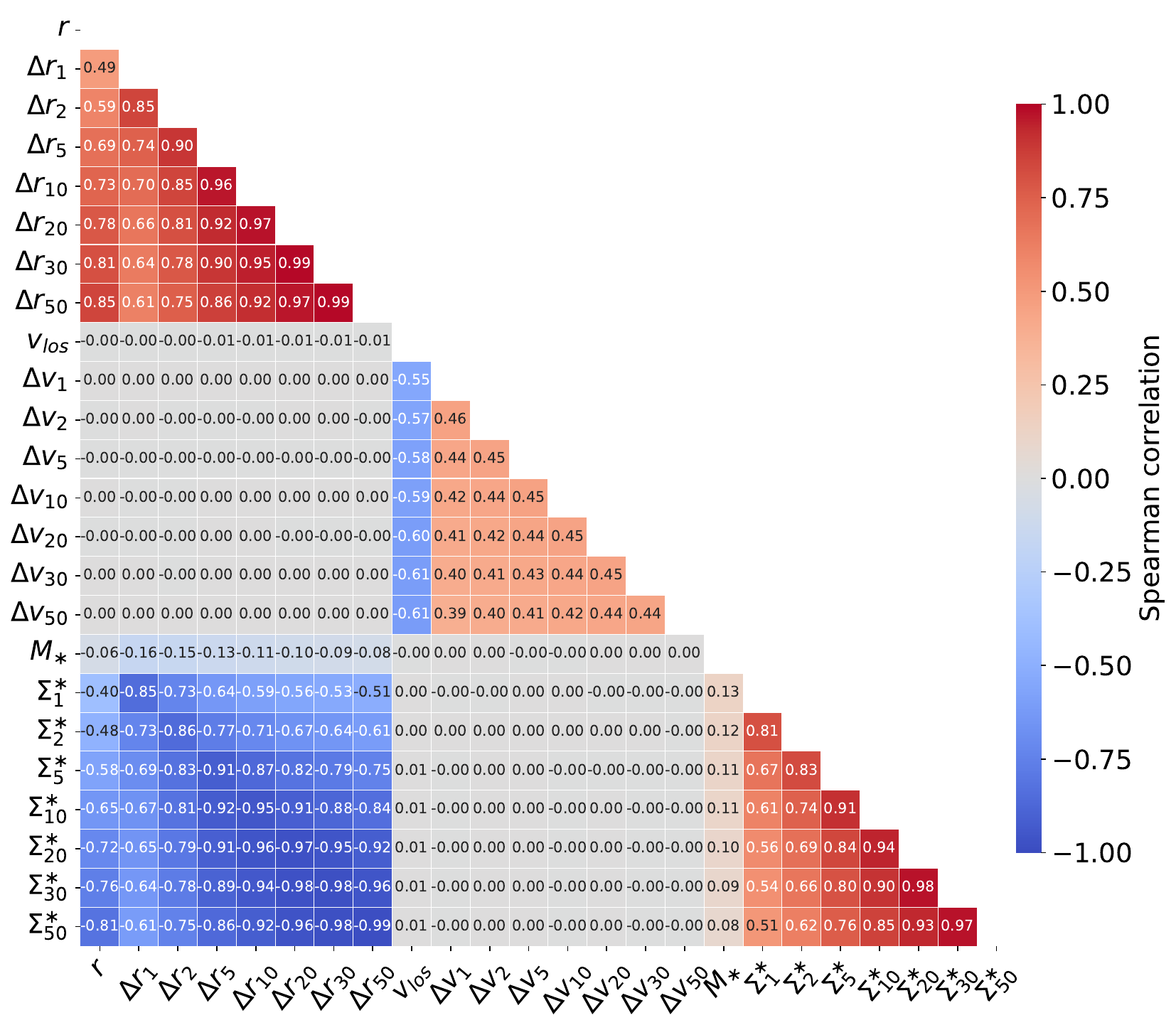}
    \caption{Spearman rank correlation matrix for the 24 input features used by the random forest classifier. Positive (negative) values indicate monotonic positive (negative) relationships between feature pairs. As expected, there are strong correlations between many of our features, in particular between the varying nearest-neighbour scales of the same quantity.}
    \label{fig:appendix_spearman_matrix}
\end{figure*}

Many of the observables considered in this work are expected to exhibit non-negligible correlations, either because they trace similar physical properties of galaxies and their environments or because they are derived from related quantities. To quantify these relationships, Figure~\ref{fig:appendix_spearman_matrix} presents the Spearman rank correlation matrix for the 24 input features used by the RF classifier.

The matrix reveals several moderate-to-strong correlations between subsets of the input features. Most notably, nearest-neighbour quantities measured at different neighbour indices are strongly positively correlated. This is expected, as there is no fundamental physical distinction between, for example, the distance to the first and second nearest neighbours. Instead, varying the neighbour index primarily changes the physical scale over which the local environment is probed. Extending these measurements out to the 50th nearest neighbour therefore enables the RF to access environmental information over a broad range of scales.

The projected cluster-centric radius is positively correlated with the nearest-neighbour projected separations, reflecting the tendency for galaxies at larger cluster-centric distances to be more widely separated (see Appendix~\ref{sec:appendix_gal_seps}). Correspondingly, local density measures are negatively correlated with projected radius.

The stellar mass of the target galaxy is only weakly correlated, if at all, with the environmental observables. For projected nearest-neighbour separations in distance and velocity, this largely reflects the impact of projection, which weakens intrinsic three-dimensional relationships. Similarly, the local mass-density estimates are computed from the summed stellar masses of neighbouring galaxies rather than the target galaxy itself, reducing any direct dependence on the target galaxy's stellar mass.

The weakest correlations are generally associated with the line-of-sight velocity observables. Projection effects and redshift-space distortions substantially dilute any intrinsic relationships between these quantities and the remaining features. These same effects also explain the weak negative correlation between the target galaxy's line-of-sight velocity and the corresponding nearest-neighbour velocity differences.

Finally, the nearest-neighbour projected separations are strongly negatively correlated with the local mass-density estimates. This is expected, as the projected separations explicitly appear in the denominator of the density calculation (Equation~\ref{eqn:mass_density}), such that larger separations naturally correspond to lower densities.

These correlations do not invalidate the feature importance analysis presented in Section~\ref{subsec:GC_RF_results}. Both permutation importance and mean decrease in impurity quantify the contribution of each feature within the full feature set, rather than assuming statistical independence among predictors. Consequently, the importance assigned to a given feature may be shared with, or partially redistributed among, correlated observables. The reported importances should therefore be interpreted as measures of the information exploited by the RF classifier, rather than as unique estimates of the physical significance of individual features.

\section{Thresholding for RF model}\label{sec:appendix_RF_thresholding}

\begin{figure}
    \centering
    \includegraphics[width=1\linewidth]{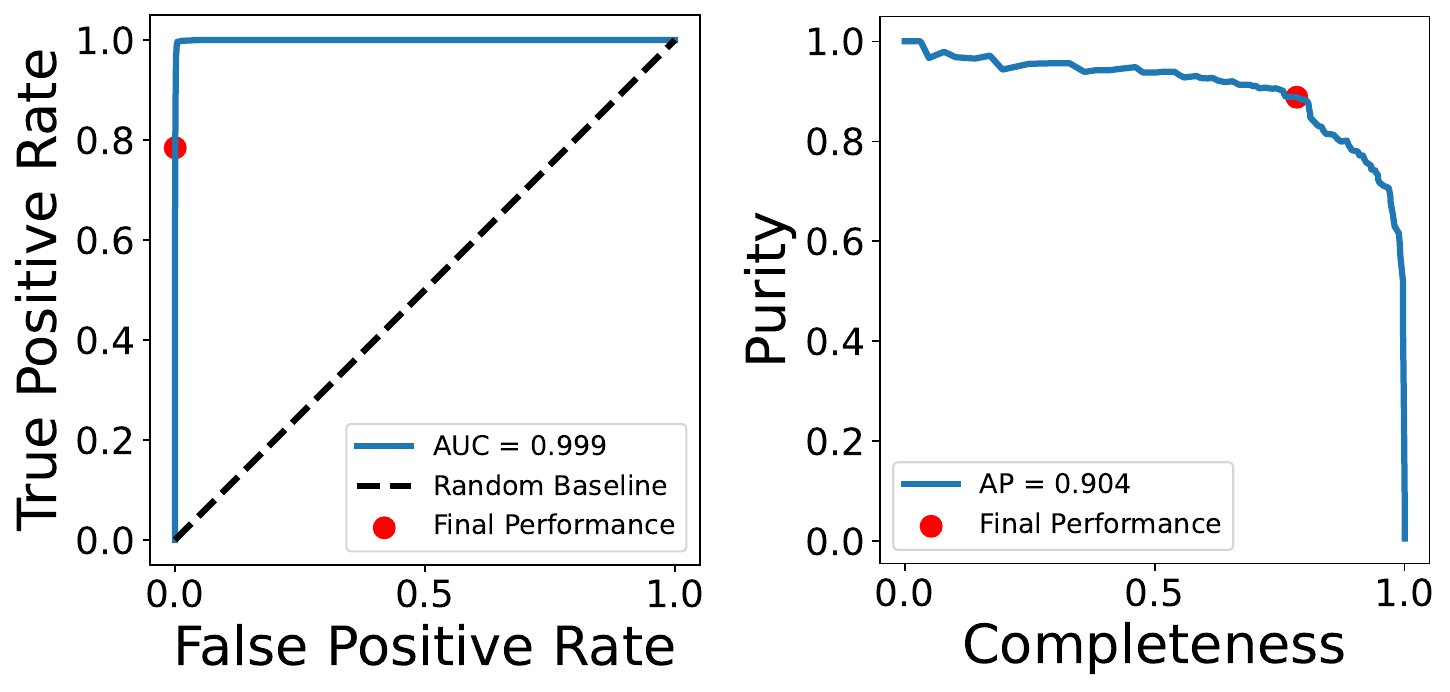}
    \caption{Receiver operating characteristic (ROC) curve (\textbf{left}) and completeness--purity (precision--recall) curve (\textbf{right}) for our random forest model. The black dashed line in the ROC panel represents the performance expected from random classification. The ROC curve strongly diverges from this baseline and approaches the ideal upper-left corner, yielding an area under the curve of 0.999, indicating excellent discriminative performance. The precision--recall curve demonstrates consistently high purity across a wide range of completeness, with an average purity of 0.904. The red points in both panels indicate the adopted classification threshold used for the results presented in this work.}
    \label{fig:RF_ROC_PR_curves}
\end{figure}

To assess the dependence of the RF classifier performance on the adopted classification threshold, Figure~\ref{fig:RF_ROC_PR_curves} presents both the receiver operating characteristic (ROC) curve and the completeness--purity (precision--recall) relation evaluated across the full range of prediction thresholds. The operating point for our RF model is highlighted in red to illustrate the balance we adopted between sample completeness and purity.

The ROC and completeness--purity curves demonstrate that the RF classifier maintains strong predictive performance over a broad range of classification thresholds. In particular, the near-unity ROC area under the curve indicates that the model can reliably separate GC and NGC populations in feature space. The precision--recall behaviour further shows that high purity is retained across most of the completeness range, with \(\mathcal{P}\approx0.90\) on average, indicating relatively low contamination even before applying a strict threshold.

Increasingly strict thresholds reduce the false positive rate and increase the purity of the predicted GC sample, but at the cost of reduced completeness. The adopted operating point balances these competing effects, avoiding overly conservative thresholds that would substantially reduce the number of recovered GCs while yielding only marginal gains in purity. This trade-off is visible in Figure~\ref{fig:RF_ROC_PR_curves}, where the precision--recall relation begins to flatten near the chosen threshold, indicating diminishing returns from stricter classification criteria.

\section{Radial trends in projected galaxy density}\label{sec:appendix_gal_seps}

\begin{figure*}
    \centering
    \includegraphics[width=1\linewidth]{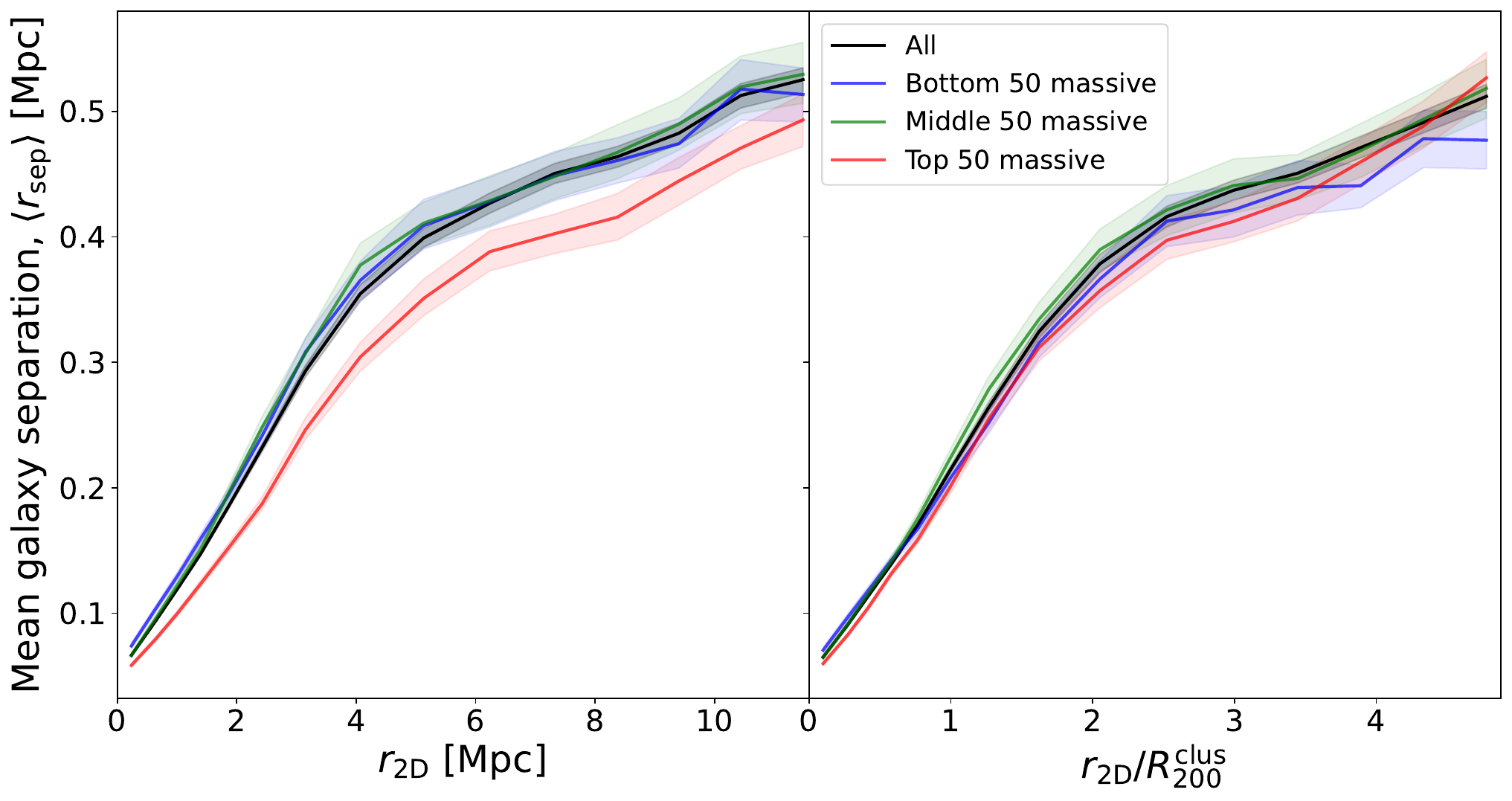}
    \caption{Mean projected nearest-neighbour galaxy separation as a function of cluster-centric radial distance in physical units (\textit{left}) and in units normalised by \(R_{200}^{\mathrm{clus}}\) (\textit{right}) for each cluster projection. The full sample is shown in black, with profiles of the 50 most massive (red), least massive (blue), and middle-mass (green) clusters overplotted for comparison. The shaded regions indicate 95\% bootstrap confidence intervals on the mean profiles. The most significant difference between the two units appears in the top 50 massive clusters, which show a large, systematic decrease in mean galaxy-galaxy separation at a given physical distance from the cluster. By accounting for the cluster mass (for which \(R_{200}^{\rm clus}\) is a proxy), the trend is washed away.}
    \label{fig:projected_separation_grad}
\end{figure*}

To contextualise the choice of linking length adopted in the main analysis, this appendix briefly examines how the projected galaxy density varies with cluster-centric radius. The resulting profiles are shown in Figure~\ref{fig:projected_separation_grad}.

The mean nearest-neighbour separation acts as a proxy for the projected galaxy number density, increasing systematically from the dense cluster core towards the more diffuse infall region. This behaviour is reflected in the profiles, which show a steep rise in separation within \(0\)–\(2\times R_{200}^{\mathrm{clus}}\), followed by a more gradual increase at larger radii. This flattening is consistent with the transition from the cluster-dominated regime to the surrounding infall environment, where the density contrast relative to the core is reduced.

The similarity between the high- and low-mass cluster subsamples when radius is expressed in units of \(R_{200}^{\rm clus}\) indicates that this radial trend is largely insensitive to cluster mass. When radius is expressed in physical units, the mean separation profiles for the full sample and the low- and intermediate-mass cluster subsamples are also similar, although the high-mass subsample exhibits a slightly lower mean separation. This suggests that the characteristic scale of galaxy separation may depend weakly on cluster mass in physical units. However, accounting for this dependence would require scaling the linking length by \(R_{200}^{\rm clus}\), which is difficult to estimate robustly from observations and would introduce additional uncertainty \citep{Old:2015}. Given that even the low-mass end of our cluster sample comprises relatively massive clusters, we therefore adopt a global linking length of \(\ell_{\perp} = 0.4~\mathrm{Mpc}\), calibrated to typical infall conditions, rather than a mass- or radius-dependent prescription. We considered the potential benefits of a variable linking length but concluded that they did not justify the additional uncertainties associated with observational estimates of cluster size. Furthermore, the scarcity of groups in the immediate vicinity of the cluster core reduces the importance of accounting for variations in the linking length in this region.

\begin{figure}
    \centering
    \includegraphics[width=1\linewidth]{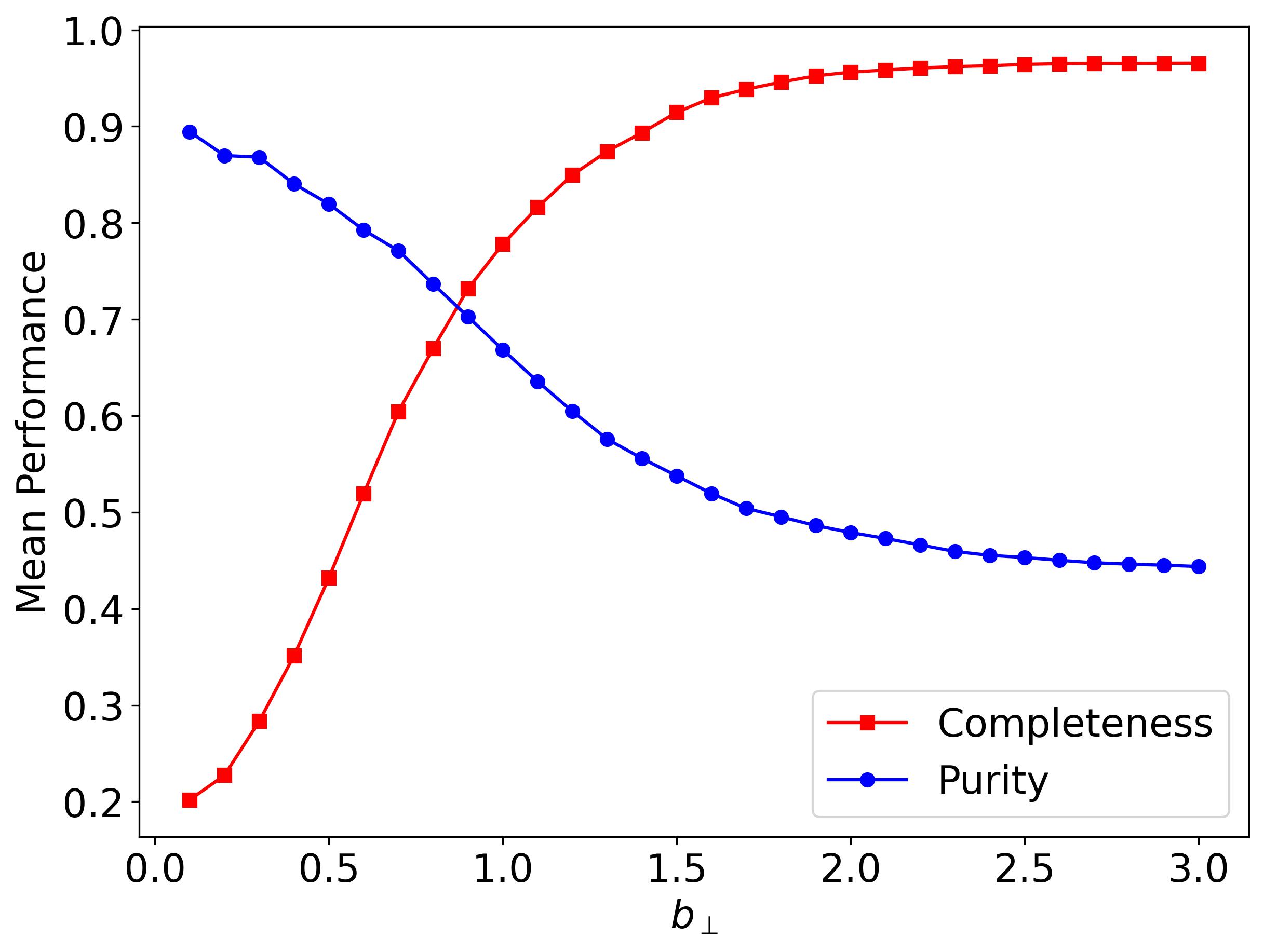}
    \caption{Mean group-specific completeness and purity as a function of linking length scale factor \(b_{\perp}\). From 0 to 1, there is a sharp change in metric scores; after 1 they begin to plateau. Hence, \(0.75\leq b_{\perp}\leq1.0\) would be a reasonable range to use for tasks like this.}
    \label{fig:c_p_vs_bperp}
\end{figure}

We also briefly motivate our choice of \(b_{\perp}=1\) by examining how the completeness and purity vary as a function of the linking length scale factor. This is shown in Figure~\ref{fig:c_p_vs_bperp}.

The optimal value of \(b_{\perp}\) depends on the relative importance assigned to completeness and purity, with values in the approximate range \(0.75 \leq b_{\perp} \leq 1.0\) providing a reasonable balance between the two metrics. We adopt \(b_{\perp}=1\) as a compromise between completeness and purity. For \(b_{\perp}<0.75\), the linking length is generally too small to establish group memberships effectively. At the smallest tested value, \(b_{\perp}=0.1\), only 112 groups form, indicating that 79\% of the predicted central galaxies acquire no additional members. For \(b_{\perp}>1\), both metrics approach a plateau, suggesting that increasing the linking length further provides little additional benefit. This behaviour is consistent with the saturation of group membership, whereby nearly all eligible galaxies within \(2\times R_{200,\mathrm{est}}^{\mathrm{GC}}\) are assigned to groups.

\section{Group property calibration}\label{sec:appendix_SM_R200_calibration}

To control runaway group growth in the FoF procedure, we impose a projected stopping scale based on the estimated group radius. Specifically, group membership is restricted to within \(2\times R_{200,\mathrm{est}}^{\mathrm{GC}}\). This choice is motivated by two considerations. First, the input catalogues are constructed to extend to \(2.5\times R_{200}^{\mathrm{grp}}\), ensuring that backsplash galaxies are retained within the true group population. Second, adopting a smaller truncation radius reduces contamination during the FoF procedure, as the projected number density of genuine group members decreases substantially in the group outskirts, making interlopers increasingly difficult to distinguish from physically associated galaxies.

The group radius used during Stage~2 is estimated from the stellar mass of the GC galaxy, which acts as a proxy for the overall group mass. We therefore calibrate a relation between GC stellar mass and the AHF-derived halo radius, \(R_{200}^{\mathrm{AHF}}\). Since the RF group finder is restricted to the infall region, this calibration is performed only for groups beyond \(R_{200}^{\mathrm{clus}}\), ensuring consistency with the selection function.

\begin{figure}
    \centering
    \includegraphics[width=1\linewidth]{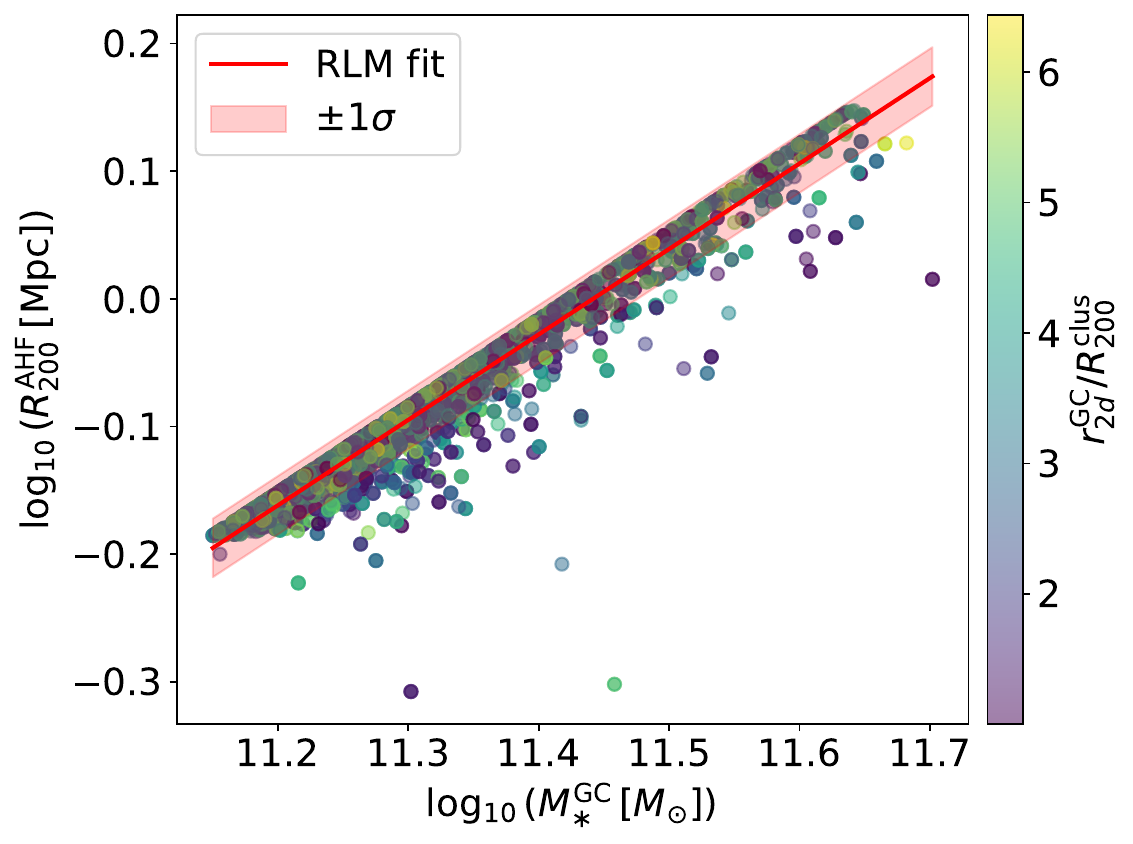}
    \caption{Group central stellar mass as a function of the corresponding AHF halo radius, \(R_{200}^{\mathrm{AHF}}\). Each point is coloured according to its normalised projected distance from the host cluster centre. The red line shows the best-fitting power-law relation used to estimate \(R_{200,\mathrm{est}}^{\mathrm{GC}}\) from the group central stellar mass. This estimated radius is subsequently used to define the Stage~2 friends-of-friends stopping scale and group escape velocity. The fitted slope is 0.67 with an intercept of \(-7.66\). While the Virial Theorem predicts \(M_{\mathrm{halo}} \propto R_{200}^{3}\) for total halo mass, a shallower scaling is expected here because stellar mass is used as a proxy for halo mass and the stellar-to-halo mass relation is non-linear.}
    \label{fig:SM_to_R200_fit}
\end{figure}

We fit a power-law relation between GC stellar mass and \(R_{200}^{\mathrm{AHF}}\) using a robust linear model \citep{Huber:1964, Huber:1981} to mitigate the impact of outliers. The resulting best-fit relation is shown in Figure~\ref{fig:SM_to_R200_fit} and is used to estimate \(R_{200,\mathrm{est}}^{\mathrm{GC}}\) for each group. The FoF stopping scale is then defined as \(2\times R_{200,\mathrm{est}}^{\mathrm{GC}}\).

\section{Observational projection effects}\label{sec:appendix_los_rsd}

\begin{figure*}
    \centering
    \includegraphics[width=1\linewidth]{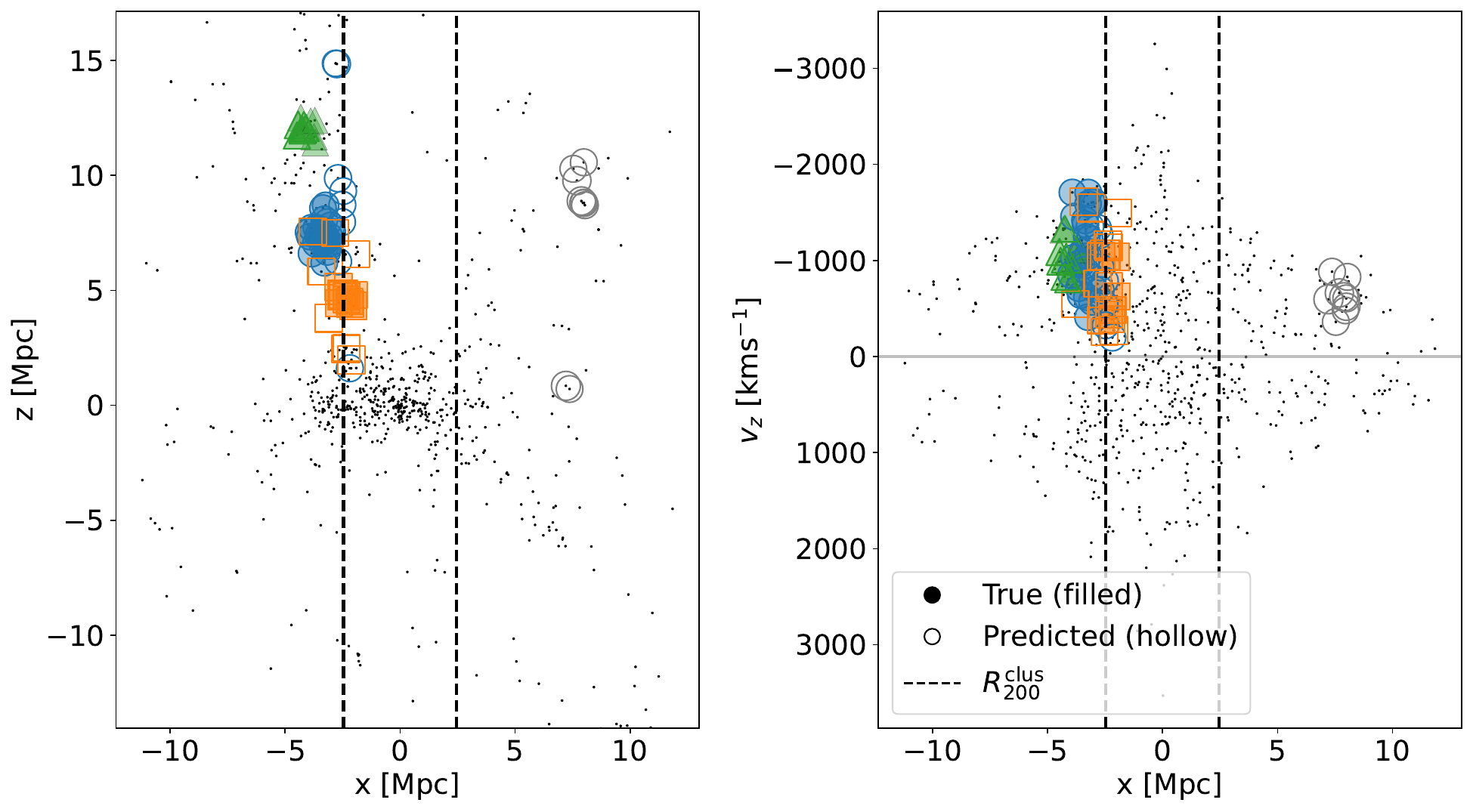}
    \caption{Example cluster shown in real space along the line of sight (\textbf{left}) and in line-of-sight velocity space (\textbf{right}). Solid markers denote true group members, while hollow markers denote the corresponding recovered friends-of-friends members. The most prominent interlopers are those in the blue and grey groups, which survive the line-of-sight velocity cut despite being physically separated.}
    \label{fig:clus_25_fof_example_side_on}
\end{figure*}

This appendix illustrates the impact of line-of-sight projection and redshift-space distortion (RSD) on the apparent structure of galaxy groups around cluster regions. In particular, Figure~\ref{fig:clus_25_fof_example_side_on} compares the line-of-sight spatial and velocity distributions of the true and predicted groups around the example cluster presented in Figure~\ref{fig:clus_25_fof_example}.

The comparison highlights how RSD alter the inferred structure of galaxy groups when projected along the line-of-sight. In redshift space, peculiar velocities introduce an increased spread in the line-of-sight velocity distribution of true groups. In contrast, the FoF recovery yields more kinematically compact associations than the underlying physical distribution. This discrepancy reflects the combined effects of projection and linking in redshift space and underscores the importance of accounting for RSD when interpreting recovered group properties.


\bsp
\label{lastpage}
\end{document}